\documentclass[aip,jcp,reprint,amsmath,amssymb,floatfix,citeautoscript,nofootinbib,numerical]{revtex4-1}
\usepackage{times}
\usepackage{mathptmx}
\DeclareMathAlphabet{\mathcal}{OMS}{cmsy}{m}{n} 
\usepackage[T1]{fontenc}
\usepackage{algorithm}
\usepackage{algpseudocode}
\usepackage{bm}
\usepackage{amsmath}
\usepackage{amssymb}
\usepackage{xcolor}
\usepackage{graphicx}
\usepackage{threeparttable}

\usepackage{hyperref}
\usepackage{cleveref}

\usepackage{siunitx}
\hypersetup{
    colorlinks=true,
    linkcolor=blue,
    urlcolor=blue,
    citecolor=blue,
}

\usepackage{braket}
\usepackage{mhchem}
\usepackage{multirow}

\newcommand{\me}{\mathrm{e}}

\definecolor{myred}{rgb}{0.8,0,0}

\usepackage[normalem]{ulem}

\usepackage{booktabs}
\usepackage{tabularx}

\begin{document}

    \title{Quartic-scaling random phase approximation for periodic solids from factorized direct ring coupled-cluster}

    \author{Xiliang Gong}
    \affiliation{Department of Chemistry and Biochemistry, University of Maryland, College Park, Maryland, 20742, USA}
    \author{Ruiheng Song}
    \affiliation{Department of Chemistry and Biochemistry, University of Maryland, College Park, Maryland, 20742, USA}
    \author{Hong-Zhou Ye}
    \email{hzye@umd.edu}
    \affiliation{Department of Chemistry and Biochemistry, University of Maryland, College Park, Maryland, 20742, USA}
    \affiliation{Institute for Physical Science and Technology, University of Maryland, College Park, Maryland, 20742, USA}

    \begin{abstract}
    We present an efficient implementation of the coupled-cluster formulation of the random phase approximation (CC-RPA) for periodic systems.
    Building on quartic-scaling molecular algorithms, we combine density fitting of the electron repulsion integrals with a Cholesky decomposition of the orbital energy denominators, reducing the CPU and memory costs to $O(N_k^2 n^4)$ and $O(N_k^2 n^3)$, respectively, where $N_k$ is the number of $k$-points and $n$ is the unit-cell size.
    Unlike the adiabatic-connection formulation, CC-RPA provides explicit wavefunction amplitudes, which we use to evaluate the second-order screened exchange (SOSEX) correction and RPA natural orbitals.
    For 10 insulators and semiconductors, CC-RPA+SOSEX based on a PBE reference yields cohesive energies with a mean absolute error of 0.05~eV, and spin-component scaling achieves a similar accuracy with a Hartree--Fock reference, mainly by reducing the same-spin RPA correlation of the open-shell atoms.
    For metals, the leading MP2 natural-orbital occupancies diverge as the $k$-point mesh is refined, whereas the RPA ones remain finite.
    Because this divergence is confined to orbitals retained in any practical truncation, MP2- and RPA-based frozen-natural-orbital CCSD perform similarly for both gapped systems and metals, provided that the RPA-based correction for the truncated virtual space includes SOSEX.
    \end{abstract}

    \maketitle

    \section{Introduction}
    \label{sec:intro}

    The random phase approximation (RPA) has emerged as a reliable method for describing electron correlation in molecular and extended systems~\cite{renRandomphaseApproximationIts2012,eshuisElectronCorrelationMethods2012}.
    RPA naturally incorporates long-range van der Waals interactions, which are missing in semilocal density functionals; it remains finite for metals, where second-order M{\o}ller--Plesset perturbation theory (MP2) diverges~\cite{gell-mannCorrelationEnergyElectron1957,shepherdManyBodyQuantumChemistry2013}; and it yields accurate lattice constants and adsorption energies across a wide range of materials~\cite{harlAccurateBulkProperties2009,harlAssessingQualityRandom2010,schimkaAccurateSurfaceAdsorption2010}.

    In practice, RPA correlation energies are most often evaluated within the adiabatic-connection fluctuation--dissipation (AC) formalism~\cite{langrethExchangecorrelationEnergyMetallic1977,gunnarssonExchangeCorrelationAtoms1976,furcheMolecularTestsRandom2001}, for which efficient algorithms based on resolution of the identity~\cite{furcheDevelopingRandomPhase2008,eshuisFastComputationMolecular2010,renResolutionofidentityApproachHartree2012}, plane waves~\cite{nguyenEfficientCalculationExact2009,harlAccurateBulkProperties2009}, and tensor hypercontraction~\cite{yehLowScalingAlgorithmRandom2023} reduce the cost to quartic or lower scaling.
    Equivalently, the RPA correlation energy can be obtained from the amplitudes of direct ring coupled-cluster doubles (drCCD), an approach referred to here as CC-RPA~\cite{scuseriaGroundStateCorrelation2008}.
    Unlike AC-RPA, CC-RPA provides explicit wavefunction amplitudes, which give straightforward access to density matrices and natural orbitals, as well as to beyond-RPA corrections such as second-order screened exchange (SOSEX)~\cite{freemanCoupledclusterExpansionApplied1977,gruneisMakingRandomPhase2009}.
    Beyond-RPA corrections have also been developed extensively within the AC framework~\cite{hesselmannCorrectDescriptionBond2011,renRenormalizedSecondorderPerturbation2013,batesCommunicationRandomPhase2013,chenRandomPhaseApproximationMethods2017}, including an AC variant of SOSEX whose diagrammatic content differs from that of the CC-based SOSEX used here~\cite{jansenEquivalenceRingcoupledCluster2010,angyanCorrelationEnergyExpressions2011}.
    For periodic systems, however, canonical drCCD scales as $O(N_k^4 n^6)$ (\cref{subsec:factorized_k_drCCD}), which has limited its application to solids.

    The CC-RPA amplitudes are particularly useful for reducing the cost of coupled-cluster calculations of solids through the frozen natural orbital (FNO) approximation~\cite{taubeFrozenNaturalOrbital2008}, in which the virtual space is truncated using natural orbitals (NOs) that are conventionally obtained from MP2.
    For metals, however, the MP2 amplitudes diverge as the thermodynamic limit is approached~\cite{shepherdManyBodyQuantumChemistry2013}, which has motivated the use of RPA-based NOs~\cite{rambergerRPANaturalOrbitals2019}.
    Meanwhile, coupled-cluster calculations of metallic systems, from the uniform electron gas to real metals, have advanced rapidly~\cite{shepherdConvergenceManybodyWavefunction2012,callahanDynamicalCorrelationEnergy2021,neufeldGroundStatePropertiesMetallic2022,mihmHowExchangeEnergy2023}, including screened and nonperturbative treatments of triple excitations that avert the divergence of CCSD(T) for metals~\cite{masiosAvertingInfraredCatastrophe2023,neufeldHighlyAccurateElectronic2023}.
    It is therefore timely to ask whether RPA-based NOs offer a practical advantage over MP2-based NOs in coupled-cluster calculations of metals.

    In this work, we extend the quartic-scaling molecular CC-RPA algorithms of He{\ss}elmann and K\'allay~\cite{hesselmannRandomphaseapproximationCorrelationMethod2012a,kallayLinearscalingImplementationDirect2015} to periodic systems by combining density fitting of the electron repulsion integrals with a Cholesky decomposition of the orbital energy denominators, reducing the CPU and memory costs to $O(N_k^2 n^4)$ and $O(N_k^2 n^3)$, respectively.
    We validate the accuracy and scaling of the resulting algorithm, benchmark CC-RPA and CC-RPA+SOSEX with Hartree--Fock (HF) and Perdew--Burke--Ernzerhof (PBE)~\cite{perdewGeneralizedGradientApproximation1996} references for 10 insulators and semiconductors, and use spin-component scaling to analyze the reference dependence of the SOSEX correction.
    As a proof of concept for metals, we also apply these methods to the bulk properties of body-centered cubic (BCC) lithium.
    Finally, we use the drCCD amplitudes to construct RPA NOs, compare RPA- and MP2-based FNO coupled-cluster singles and doubles (FNO-CCSD) for diamond, lithium, and copper, and analyze why MP2-based FNO-CCSD remains well behaved for metals.
    The present algorithm has also enabled RPA-based local natural orbital coupled-cluster calculations~\cite{songRandomPhaseApproximationbased2026}.

    \section{Theory}
    \label{sec:theory}

    Throughout this work, we consider a solid modeled by a simulation cell with periodic boundary conditions.
    The first Brillouin zone is sampled by a uniform mesh of $N_k$ $k$-points.
    The mean-field reference $\Phi$ is a single determinant of crystalline spin-orbitals $\psi_{p}^{\bm{k}}$ with orbital (band) energies $\varepsilon_{p}^{\bm{k}}$.
    We use $p, q, r, \ldots$ to label general crystalline orbitals, $i, j, k, \ldots$ for occupied orbitals, and $a, b, c, \ldots$ for virtual orbitals.
    In the analysis of computational scaling, we use $n$ to denote quantities that scale with the unit cell size.
    In the crystalline orbital basis, integrals and wavefunction amplitudes are nonzero only when the associated $k$-points satisfy crystal momentum conservation.
    For example, both the electron repulsion integrals (ERIs) $V_{pqrs}^{\bm{k}_1\bm{k}_2\bm{k}_3\bm{k}_4}$ [in chemists' notation, $(11|22)$] and the double-excitation amplitudes $T_{iajb}^{\bm{k}_1\bm{k}_2\bm{k}_3\bm{k}_4}$ nominally depend on four $k$-points, but only three of them are independent because
    \begin{equation}    \label{eq:crystal_mom_conserv}
        (\bm{k}_{12} + \bm{k}_{34} + \bm{G}) \cdot \bm{R} = 0,
    \end{equation}
    where $\bm{k}_{ij} = -\bm{k}_i + \bm{k}_j$, $\bm{R}$ is an arbitrary direct lattice vector, and $\bm{G}$ is an appropriate reciprocal lattice vector.
    In what follows, a primed summation runs only over the independent $k$-points, with the remaining $k$-point(s) fixed by \cref{eq:crystal_mom_conserv}.

    \subsection{Periodic CC-RPA}
    \label{subsec:k_drCCD}

    For a given mean-field reference $\Phi$, the RPA total energy is
    \begin{equation}    \label{eq:E_RPA}
        E_{\textrm{RPA}}[\Phi]
            = E_{\textrm{HF}}[\Phi] + E_{\textrm{c,RPA}}[\Phi],
    \end{equation}
    where $E_{\textrm{HF}}[\Phi] = \braket{\Phi | \hat{H} | \Phi}$ is the HF energy expression evaluated with the reference determinant and $E_{\textrm{c,RPA}}$ is the RPA correlation energy.
    Within the CC-RPA framework, $E_{\textrm{c,RPA}}$ is computed as
    \begin{equation}    \label{eq:Ec_RPA}
        E_{\textrm{c,RPA}}
            = \frac{1}{2N_k^3} \sum_{\bm{k}_i\bm{k}_a\bm{k}_j}{}' \sum_{iajb}
            T_{iajb}^{\bm{k}_i\bm{k}_a\bm{k}_j \bm{k}_b}
            V_{iajb}^{\bm{k}_i\bm{k}_a\bm{k}_j \bm{k}_b},
    \end{equation}
    where the $T$ amplitudes are the solution of the drCCD amplitude equation~\cite{scuseriaGroundStateCorrelation2008},
    \begin{equation}    \label{eq:drCCD_Tamp_eqn}
    \begin{split}
        &\Delta^{\bm{k}_i\bm{k}_a\bm{k}_j\bm{k}_b}_{iajb}
        T^{\bm{k}_i\bm{k}_a\bm{k}_j\bm{k}_b}_{iajb}
        + V_{iajb}^{\bm{k}_i\bm{k}_a\bm{k}_j\bm{k}_b*}  \\
        &\quad{} + \frac{1}{N_k} \sum_{\bm{k}_k}{}' \sum_{kc}
        V^{\bm{k}_i\bm{k}_a\bm{k}_c\bm{k}_k*}_{iack}
        T^{\bm{k}_k\bm{k}_c\bm{k}_j\bm{k}_b}_{kcjb} \\
        &\quad{} + \frac{1}{N_k} \sum_{\bm{k}_k}{}' \sum_{kc}
        T^{\bm{k}_i\bm{k}_a\bm{k}_k\bm{k}_c}_{iakc}
        V^{\bm{k}_k\bm{k}_c\bm{k}_b\bm{k}_j}_{kcbj} \\
        &\quad{} + \frac{1}{N_k^2} \sum_{\bm{k}_k \bm{k}_l}{}' \sum_{kcld}
        T^{\bm{k}_i\bm{k}_a\bm{k}_k\bm{k}_c}_{iakc}
        V_{kcld}^{\bm{k}_k\bm{k}_c\bm{k}_l\bm{k}_d}
        T^{\bm{k}_l\bm{k}_d\bm{k}_j\bm{k}_b}_{ldjb}
            = 0,
    \end{split}
    \end{equation}
    with \(
        \Delta_{iajb}^{\bm{k}_i\bm{k}_a\bm{k}_j\bm{k}_b}
            = -\varepsilon_{i}^{\bm{k}_i}+\varepsilon_{a}^{\bm{k}_a}
            -\varepsilon_{j}^{\bm{k}_j}+\varepsilon_{b}^{\bm{k}_b}
    \) and the asterisk denoting complex conjugation.
    The drCCD amplitude equation is an exact reformulation of the (direct) RPA eigenvalue problem for particle--hole excitations~\cite{scuseriaGroundStateCorrelation2008}.
    Being quadratic in $T$, \cref{eq:drCCD_Tamp_eqn} has multiple solutions, only one of which is physical and yields the correct RPA correlation energy~\cite{songUnphysicalSolutionsCoupledclusterbased2025}.
    With proper numerical techniques~\cite{songUnphysicalSolutionsCoupledclusterbased2025}, the physical solution can be uniquely identified and validated, making drCCD a numerically robust alternative to other formulations of RPA.
    From now on, we use drCCD and CC-RPA interchangeably and always assume that $T$ is the physical solution.

    \subsection{Efficient implementation of periodic CC-RPA through factorization}
    \label{subsec:factorized_k_drCCD}

    As written, the CPU cost of iteratively solving the drCCD equation (\ref{eq:drCCD_Tamp_eqn}) scales as \(
        O(N_k^4 n^6)
    \) due to the tensor contraction in the last term.
    In addition, storing the $T$ amplitudes leads to a memory cost of \(
        O(N_k^3 n^4)
    \).
    In this section, we show that the CPU and memory costs can be reduced to \(
        O(N_k^2 n^4)
    \) and \(
        O(N_k^2 n^3)
    \), respectively, by factorizing \cref{eq:drCCD_Tamp_eqn}, following previous work by He{\ss}elmann~\cite{hesselmannRandomphaseapproximationCorrelationMethod2012a} and by K\'{a}llay~\cite{kallayLinearscalingImplementationDirect2015}.

    First, the ERIs are factorized using density fitting (DF)~\cite{whittenCoulombicPotentialEnergy1973,feyereisenUseApproximateIntegrals1993,sunGaussianPlanewaveMixed2017,yeFastPeriodicGaussian2021},
    \begin{equation}    \label{eq:df_eri}
        V_{pqrs}^{\bm{k}_p\bm{k}_q\bm{k}_r\bm{k}_s}
            \approx \sum_{P}^{n_{\textrm{aux}}}
            J_{pqP}^{\bm{k}_p \bm{k}_q \bm{k}_{pq}}
            J_{rsP}^{\bm{k}_r \bm{k}_s \bm{k}_{rs}},
    \end{equation}
    where $P$ labels a set of $n_{\textrm{aux}}$ auxiliary basis functions ($\chi_P^{\bm{k}}$) per $k$-point and $J_{pqP}^{\bm{k}_p \bm{k}_q \bm{k}_{pq}}$ are the DF factors.
    With DF, \cref{eq:drCCD_Tamp_eqn} can be rewritten as
    \begin{equation}    \label{eq:drCCD_Tamp_eqn_fac1}
        T_{iajb}^{\bm{k}_i\bm{k}_a\bm{k}_j\bm{k}_b}
            = -\left(\Delta_{iajb}^{\bm{k}_i\bm{k}_a\bm{k}_j\bm{k}_b}\right)^{-1}
            \sum_{P}^{n_{\textrm{aux}}}
            U_{iaP}^{\bm{k}_i \bm{k}_a \bm{k}_{ia}}
            U_{jbP}^{\bm{k}_j \bm{k}_b \bm{k}_{jb}},
    \end{equation}
    where we have introduced the $U$ amplitudes,
    \begin{equation}    \label{eq:Uamp_def}
        U_{iaP}^{\bm{k}_i \bm{k}_a \bm{k}_{ia}}
            = J_{iaP}^{\bm{k}_i \bm{k}_a \bm{k}_{ia}*}
            + \frac{1}{N_k} \sum_{\bm{k}_k}{}' \sum_{kc}
            T_{iakc}^{\bm{k}_i\bm{k}_a\bm{k}_k\bm{k}_c}
            J_{kcP}^{\bm{k}_k \bm{k}_c \bm{k}_{kc}}.
    \end{equation}
    The primed summation in \cref{eq:Uamp_def} runs over $\bm{k}_k$ only, with $\bm{k}_c$ determined by $\bm{k}_i$, $\bm{k}_a$, and $\bm{k}_k$ through crystal momentum conservation [\cref{eq:crystal_mom_conserv}].
    Using DF alone reduces the CPU cost of drCCD to \(
        O(N_k^3 n^5)
    \) but leaves the $O(N_k^3 n^4)$ memory cost unchanged because the $T$ amplitudes still need to be stored.
    To remove this bottleneck, we further factorize the orbital energy denominator~\cite{kochSizeintensiveDecompositionOrbital2000} using Cholesky decomposition~\cite{beebeSimplificationsGenerationTransformation1977,aquilanteCholeskyDecompositionTechniques2011},
    \begin{equation}    \label{eq:cd_denom}
        \left( \Delta_{iajb}^{\bm{k}_i\bm{k}_a\bm{k}_j\bm{k}_b} \right)^{-1}
            \approx \sum_{w}^{N_{\textrm{CD}}}
            \tau_{iaw}^{\bm{k}_i\bm{k}_a\bm{k}_{ia}}
            \tau_{jbw}^{\bm{k}_j\bm{k}_b\bm{k}_{jb}},
    \end{equation}
    which allows \cref{eq:drCCD_Tamp_eqn_fac1} to be rewritten as
    \begin{equation}    \label{eq:drCCD_Tamp_eqn_fac2}
        T_{iajb}^{\bm{k}_i\bm{k}_a\bm{k}_j\bm{k}_b}
            = -\sum_{w}^{N_{\textrm{CD}}}
            \tau_{iaw}^{\bm{k}_i \bm{k}_a \bm{k}_{ia}}
            \left(
                \sum_{P}^{n_{\textrm{aux}}}
                U_{iaP}^{\bm{k}_i \bm{k}_a \bm{k}_{ia}}
                U_{jbP}^{\bm{k}_j \bm{k}_b \bm{k}_{jb}}
            \right)
            \tau_{jbw}^{\bm{k}_j \bm{k}_b \bm{k}_{jb}},
    \end{equation}
    where $N_{\textrm{CD}}$ is the number of Cholesky vectors; typically, $5$--$10$ Cholesky vectors suffice to achieve an energy accuracy better than $10^{-6}$~Ha, independent of system size~\cite{kochSizeintensiveDecompositionOrbital2000}.
    Finally, substituting \cref{eq:drCCD_Tamp_eqn_fac2} into \cref{eq:Uamp_def} eliminates $T$ completely and leads to the factorized drCCD equation for the $U$ amplitudes,
    \begin{equation}    \label{eq:drCCD_Uamp_eqn}
    \begin{split}
        U_{iaP}^{\bm{k}_i\bm{k}_a\bm{k}_{ia}}
            &= J_{iaP}^{\bm{k}_i\bm{k}_a\bm{k}_{ia}*}
            -\sum_{w}^{N_{\textrm{CD}}}
                \sum_{Q}^{n_{\textrm{aux}}}
                \tau_{iaw}^{\bm{k}_i\bm{k}_a\bm{k}_{ia}}
                U_{iaQ}^{\bm{k}_i\bm{k}_a\bm{k}_{ia}}   \\
            &\quad{}\times
            \frac{1}{N_k} \sum_{\bm{k}_j}{}' \sum_{jb}
                \tau_{jbw}^{\bm{k}_j\bm{k}_b\bm{k}_{jb}}
                U_{jbQ}^{\bm{k}_j\bm{k}_b\bm{k}_{jb}}
                J_{jbP}^{\bm{k}_j\bm{k}_b\bm{k}_{jb}}.
    \end{split}
    \end{equation}
    Once $U$ is determined, the CC-RPA correlation energy [\cref{eq:Ec_RPA}] can be calculated from $U$ without reconstructing $T$,
    \begin{equation}    \label{eq:Ec_RPA_U}
        E_{\textrm{c,RPA}}
            = \frac{1}{2N_k^2} \sum_{\bm{k}_i\bm{k}_a}\sum_{iaP}
            \left(
                U_{iaP}^{\bm{k}_i\bm{k}_a\bm{k}_{ia}}
                - J_{iaP}^{\bm{k}_i\bm{k}_a\bm{k}_{ia}*}
            \right)
            J_{iaP}^{\bm{k}_i\bm{k}_a\bm{k}_{ia}}.
    \end{equation}
    \Cref{eq:drCCD_Uamp_eqn,eq:Ec_RPA_U} form a self-contained reformulation of drCCD using only the $U$ amplitudes.

    The memory cost of the factorized drCCD is $O(N_k^2 n^3)$, arising from storing both the DF factors $J$ and the amplitudes $U$.
    As written, the CPU cost of solving the factorized amplitude equation (\ref{eq:drCCD_Uamp_eqn}) scales as $O(N_k^3 n^4)$, because the inner summation over $\bm{k}_j$ is repeated for every pair $(\bm{k}_i, \bm{k}_a)$.
    (Here and below, the system-size-independent $N_{\textrm{CD}}$ is omitted from the scaling analysis.)
    However, this cost can be reduced to $O(N_k^2 n^4)$ by rewriting \cref{eq:drCCD_Uamp_eqn} as
    \begin{equation}    \label{eq:drCCD_Uamp_eqn_W}
        U_{iaP}^{\bm{k}_i\bm{k}_a\bm{k}_{ia}}
            = J_{iaP}^{\bm{k}_i\bm{k}_a\bm{k}_{ia}*}
            -\sum_{w}^{N_{\textrm{CD}}} \sum_{Q}^{n_{\textrm{aux}}}
            \tau_{iaw}^{\bm{k}_i\bm{k}_a\bm{k}_{ia}}
            U_{iaQ}^{\bm{k}_i\bm{k}_a\bm{k}_{ia}}
            W_{QPw}^{-\bm{k}_{ia}},
    \end{equation}
    where we have introduced the intermediate
    \begin{equation}    \label{eq:W_def}
        W_{QPw}^{\bm{q}}
            = \frac{1}{N_k} \sum_{\bm{k}_j}{}' \sum_{jb}
            \tau_{jbw}^{\bm{k}_j\bm{k}_b\bm{q}}
            U_{jbQ}^{\bm{k}_j\bm{k}_b\bm{q}}
            J_{jbP}^{\bm{k}_j\bm{k}_b\bm{q}},
    \end{equation}
    in which $\bm{k}_b$ is fixed by $\bm{k}_j$ and $\bm{q}$.
    Since $W$ depends only on the momentum transfer $\bm{q}$, it can be built once per iteration for all $N_k$ values of $\bm{q}$ at $O(N_k^2 n^4)$ CPU cost and stored at a modest $O(N_k n^2)$ memory cost.
    Evaluating \cref{eq:drCCD_Uamp_eqn_W} for all $(\bm{k}_i, \bm{k}_a)$ pairs then also costs $O(N_k^2 n^4)$, which is the overall CPU cost per iteration of the factorized drCCD.

    \subsection{CC-SOSEX and spin-component scaling}
    \label{subsec:SOSEX_SCS}

    Because CC-RPA provides explicit wavefunction amplitudes, energies and properties beyond $E_{\textrm{c,RPA}}$ can be computed straightforwardly.
    In this work, we explore two directions: improving the correlation energy beyond RPA (this subsection) and using RPA natural orbitals to accelerate CCSD (\cref{subsec:FNO}).
    We first improve upon $E_{\textrm{c,RPA}}$ by including the SOSEX energy~\cite{freemanCoupledclusterExpansionApplied1977,gruneisMakingRandomPhase2009}, which leads to the CC-RPA+SOSEX method,
    \begin{equation}    \label{eq:E_RPA_SOSEX}
        E_{\textrm{RPA+SOSEX}}[\Phi]
            = E_{\textrm{RPA}}[\Phi] + E_{\textrm{c,SOSEX}}[\Phi],
    \end{equation}
    where $E_{\textrm{c,SOSEX}}$ is evaluated non-iteratively from the converged drCCD amplitudes,
    \begin{equation}    \label{eq:Ec_SOSEX}
        E_{\textrm{c,SOSEX}}
            = - \frac{1}{2N_k^3} \sum_{\bm{k}_i\bm{k}_a\bm{k}_j}{}' \sum_{iajb}
            T_{iajb}^{\bm{k}_i\bm{k}_a\bm{k}_j \bm{k}_b}
            V_{ibja}^{\bm{k}_i\bm{k}_b\bm{k}_j \bm{k}_a}.
    \end{equation}
    RPA+SOSEX is free of the one-electron self-correlation error of RPA and has been shown to improve upon RPA for the atomization energies of molecules and solids~\cite{gruneisMakingRandomPhase2009,paierHybridFunctionalsIncluding2010}.

    We further consider spin-component scaling (SCS), originally introduced for MP2~\cite{grimmeImprovedSecondorderMollerPlesset2003} and later applied to periodic MP2 for solids~\cite{goldzakAccurateThermochemistryCovalent2022} and to direct RPA~\cite{mezeiConstructionSpinComponentScaled2017}.
    Because SOSEX contributes only to same-spin pairs, SCS allows us to test how much of the SOSEX correction is needed.
    We split the CC-RPA+SOSEX correlation energy into opposite-spin (OS) and same-spin (SS) contributions,
    \begin{subequations}    \label{eq:E_OS_SS}
    \begin{align}
        E_{\textrm{OS}}
            &= \frac{1}{2N_k^3} \sum_{\bm{k}_i\bm{k}_a\bm{k}_j}{}' \sum_{iajb}^{\sigma_i \neq \sigma_j}
            T_{iajb}^{\bm{k}_i\bm{k}_a\bm{k}_j\bm{k}_b}
            V_{iajb}^{\bm{k}_i\bm{k}_a\bm{k}_j\bm{k}_b}
        \\
        E_{\textrm{SS}}
            &= \frac{1}{2N_k^3} \sum_{\bm{k}_i\bm{k}_a\bm{k}_j}{}' \sum_{iajb}^{\sigma_i = \sigma_j}
            T_{iajb}^{\bm{k}_i\bm{k}_a\bm{k}_j\bm{k}_b}
            \left(
                V_{iajb}^{\bm{k}_i\bm{k}_a\bm{k}_j\bm{k}_b}
                - V_{ibja}^{\bm{k}_i\bm{k}_b\bm{k}_j\bm{k}_a}
            \right),
    \end{align}
    \end{subequations}
    where $\sigma_i$ is the spin of orbital $i$.
    For a closed-shell reference, $E_{\textrm{OS}} = \tfrac12 E_{\textrm{c,RPA}}$ and $E_{\textrm{SS}} = \tfrac12 E_{\textrm{c,RPA}} + E_{\textrm{c,SOSEX}}$.
    We then scale the two components independently, as in SCS-MP2~\cite{grimmeImprovedSecondorderMollerPlesset2003,jungScaledOppositespinSecond2004,goldzakAccurateThermochemistryCovalent2022},
    \begin{equation}    \label{eq:E_SCS}
        E_{\textrm{c}}^{\textrm{SCS}}
            = c_{\textrm{OS}} E_{\textrm{OS}} + c_{\textrm{SS}} E_{\textrm{SS}},
    \end{equation}
    which, for a closed-shell reference, recovers CC-RPA for $(c_{\textrm{OS}}, c_{\textrm{SS}}) = (2,0)$ and CC-RPA+SOSEX for $(1,1)$.
    For open-shell systems, such as the isolated atoms entering the cohesive energies, the RPA correlation energy no longer splits equally between the spin channels, and the SCS total energy is evaluated from unrestricted drCCD amplitudes as
    \begin{equation}    \label{eq:E_SCS_uhf}
        E^{\textrm{SCS}}
            = E_{\textrm{HF}}[\Phi]
            + c_{\textrm{OS}} (E_{\alpha\beta} + E_{\beta\alpha})
            + c_{\textrm{SS}} \left( E_{\alpha\alpha} + E_{\beta\beta} \right),
    \end{equation}
    where $E_{\sigma\sigma'}$ denotes the contribution of $\sigma\sigma'$ pairs to \cref{eq:E_OS_SS}.
    The opposite-spin terms $E_{\alpha\beta} = E_{\beta\alpha}$ contain only RPA contributions, whereas the same-spin terms $E_{\alpha\alpha}$ and $E_{\beta\beta}$ contain both RPA and SOSEX contributions.

    \subsection{CC-RPA natural orbitals}
    \label{subsec:FNO}

    We next explore the use of RPA NOs to accelerate periodic CCSD within the FNO approximation~\cite{taubeFrozenNaturalOrbital2008}.
    In FNO-CCSD, the cost of CCSD is reduced by truncating the virtual space to the virtual NOs with the largest occupancies.
    The virtual NOs
    \begin{equation}    \label{eq:NO_def}
        \xi_{c}^{\bm{k}}
            = \sum_{a} \psi_{a}^{\bm{k}} X_{ac}^{\bm{k}}
    \end{equation}
    are the orbitals that diagonalize the virtual--virtual block of the one-particle density matrix,
    \begin{equation}    \label{eq:DM_eig}
        D_{ab}^{\bm{k}}
            = \sum_{c} n_{c}^{\bm{k}} X_{ac}^{\bm{k}} X_{bc}^{\bm{k}*},
    \end{equation}
    and the eigenvalues $n_{c}^{\bm{k}}$ are the NO occupancies.
    In conventional FNO-CCSD, the virtual NOs are obtained from the (unrelaxed) MP2 density matrix~\cite{taubeFrozenNaturalOrbital2008},
    \begin{equation}    \label{eq:DM_MP2}
        D_{ab}^{\bm{k}}
            = \frac{1}{N_k^2} \sum_{\bm{k}_i \bm{k}_j}{}' \sum_{ijc}
            T_{iajc}^{(1)\bm{k}_i\bm{k}\bm{k}_j\bm{k}_c}
            \left(
                T_{ibjc}^{(1)\bm{k}_i\bm{k}\bm{k}_j\bm{k}_c*}
                - T_{icjb}^{(1)\bm{k}_i\bm{k}_c\bm{k}_j\bm{k}*}
            \right),
    \end{equation}
    where \(
        T_{iajb}^{(1)\bm{k}_i\bm{k}_a\bm{k}_j\bm{k}_b}
            = -V_{iajb}^{\bm{k}_i\bm{k}_a\bm{k}_j\bm{k}_b*}/\Delta_{iajb}^{\bm{k}_i\bm{k}_a\bm{k}_j\bm{k}_b}
    \) are the first-order (MP2) amplitudes.
    Using RPA instead of MP2 for NO construction has been explored previously~\cite{rambergerRPANaturalOrbitals2019}, where the RPA density matrix was calculated within the Green's function framework.
    In this work, we instead insert the drCCD $T$ amplitudes into \cref{eq:DM_MP2} to obtain an approximate RPA density matrix and hence RPA NOs.
    This approach has already been used to construct RPA-based local natural orbitals for local natural orbital coupled-cluster (LNO-CC) calculations of molecules and solids~\cite{songRandomPhaseApproximationbased2026}.
    A rigorous RPA one-particle density matrix can be obtained from linear-response theory, e.g., through the Lagrangian formalism developed for analytical RPA gradients~\cite{rekkedalCommunicationAnalyticGradients2013,burowAnalyticalFirstOrderMolecular2014}; the simpler MP2-like expression used here avoids solving additional response equations.
    The resulting RPA-based FNO-CCSD is compared with the conventional MP2-based FNO-CCSD for solids in \cref{subsec:fno}.

    Evaluating properties other than $E_{\textrm{c,RPA}}$, such as the SOSEX energy [\cref{eq:Ec_SOSEX}] and the drCCD density matrix [\cref{eq:DM_MP2}], requires the $T$ amplitudes.
    We reconstruct $T$ from $U$ using \cref{eq:drCCD_Tamp_eqn_fac2} one $(\bm{k}_i, \bm{k}_a, \bm{k}_j)$ block at a time, which avoids storing the full $T$ tensor.
    This step is non-iterative, is performed once after the factorized drCCD equations have converged, and costs $O(N_k^3 n^5)$ CPU time and $O(n^4)$ additional memory.
    This is the same scaling as that of a DF-MP2 energy or density matrix calculation with $k$-point sampling.
    Therefore, while the CC-RPA correlation energy itself is obtained at $O(N_k^2 n^4)$ cost, the SOSEX correction and the RPA NOs come at the additional cost of roughly one DF-MP2 calculation, which dominates asymptotically.

    \section{Computational details}
    \label{sec:comp_details}

    The factorized $k$-point drCCD method has been implemented in a development version of the PySCF code~\cite{sunPySCFPythonbasedSimulations2018,sunRecentDevelopmentsPySCF2020,sunPythonSimulationsChemistry2026}, which uses translation-symmetry-adapted Gaussian-type orbitals as basis functions and libcint~\cite{sunLibcintEfficientGeneral2015} for Gaussian integral evaluation.
    All calculations except those for lithium metal are performed with all-electron nuclear potentials and modified cc-pVXZ basis sets constructed following Ref.~\onlinecite{yeCorrelationConsistentGaussianBasis2022}.
    The [He] core electrons of B--F, the [Ne] core electrons of Al--Cl, and the [Ar] core electrons of Cu are kept frozen in correlated calculations, whereas all electrons of Li are correlated.
    For lithium metal, we use the small-core Goedecker--Teter--Hutter (GTH) pseudopotential~\cite{goedeckerSeparableDualspaceGaussian1996,hartwigsenRelativisticSeparableDualspace1998} and the corresponding GTH-cc-pVXZ basis sets~\cite{hutterGTHPseudopotentials2019,yeCorrelationConsistentGaussianBasis2022} and again correlate all electrons.
    Both the modified all-electron cc-pVXZ and the GTH-cc-pVXZ basis sets retain the correlation-consistent structure of the standard cc-pVXZ basis sets~\cite{dunningGaussianBasisSets1989} but use less diffuse valence functions.
    This avoids the severe linear dependencies that the standard cc-pVTZ and cc-pVQZ basis sets exhibit in solids and allows extrapolation to the complete basis set (CBS) limit.
    For HF and density functional theory (DFT) energies, we use the exponential formula from Ref.~\citenum{varandasCBSExtrapolationHartree2019} to reach the CBS limit,
    \begin{equation}    \label{eq:EHF_cbs}
        E^{\textrm{HF}}_{X}
            = E^{\textrm{HF}}_{\textrm{CBS}} + A \me^{-\beta X},
    \end{equation}
    where $X$ is the basis set cardinal number ($2$ for DZ, $3$ for TZ, and $4$ for QZ), $\beta = 1.54$ for (TZ,QZ) extrapolation, and $A$ is a fitting parameter.
    For RPA and SOSEX correlation energies, we use the commonly employed $X^{-3}$ formula for correlation-consistent basis sets~\cite{helgakerBasissetConvergenceCorrelated1997,halkierBasissetConvergenceCorrelated1998},
    \begin{equation}    \label{eq:Ecorr_cbs}
        E^{\textrm{corr}}_{X}
            = E^{\textrm{corr}}_{\textrm{CBS}} + B X^{-3},
    \end{equation}
    where $B$ is a fitting parameter.
    The ERIs are approximated by range-separated DF~\cite{yeFastPeriodicGaussian2021,yeTightDistancedependentEstimators2021} with optimized auxiliary basis functions.
    The AC-RPA calculations used for comparison in \cref{subsec:conv_chol_vec,subsec:computational_cost} are performed with the PySCF implementation of Ref.~\onlinecite{zhuAllElectronGaussianBasedG0W02021} using $40$ quadrature points for the imaginary-frequency integration.
    The number of Cholesky vectors, $N_{\textrm{CD}}$, is chosen such that the normalized inverse orbital energy denominator is fitted to a user-specified accuracy,
    \begin{equation}    \label{eq:Cholesky_error}
        \max \left|
            2 E_{\textrm{gap}} \left[
                \left( \Delta_{iajb}^{\bm{k}_i\bm{k}_a\bm{k}_j\bm{k}_b} \right)^{-1}
                - \sum_{w}^{N_{\textrm{CD}}}
                \tau_{iaw}^{\bm{k}_i\bm{k}_a\bm{k}_{ia}}
                \tau_{jbw}^{\bm{k}_j\bm{k}_b\bm{k}_{jb}}
            \right]
        \right| < \tau_{\textrm{CD}},
    \end{equation}
    where $E_{\textrm{gap}}$ is the gap between the lowest virtual and the highest occupied orbital energies over the $k$-point mesh, so that the factor $2 E_{\textrm{gap}}$ normalizes the inverse denominator to $(0,1]$.
    In this work, we use $\tau_{\textrm{CD}} = 10^{-5}$, which typically selects fewer than $10$ Cholesky vectors and yields an energy accuracy significantly better than $10^{-6}$~Ha per atom, as shown in \cref{subsec:conv_chol_vec}.

    The integrable singularity of the Coulomb potential at $\bm{G}=\bm{0}$ in the HF exchange is treated using the Ewald probe-charge method~\cite{paierScreenedHybridDensity2006,broqvistHybridfunctionalCalculationsPlanewave2009,sundararamanRegularizationCoulombSingularity2013},
    which amounts to shifting the HF occupied orbital energies by $-v_{\textrm{M}}$ and the HF total energy by $-n_{\textrm{e}} v_{\textrm{M}} / 2$, where $v_{\textrm{M}}$ is the Madelung constant and $n_{\textrm{e}}$ is the number of electrons per cell.
    For insulators and semiconductors, the first Brillouin zone is sampled using a uniform $k$-point mesh of size $N_k$ that always includes the $\Gamma$ point.
    Both the HF energy and the RPA and SOSEX correlation energies obtained from a series of finite-$N_k$ calculations are extrapolated to the thermodynamic limit (TDL) according to their asymptotic behavior~\cite{gruneisSecondorderMollerPlesset2010,goldzakAccurateThermochemistryCovalent2022},
    \begin{equation}    \label{eq:Egapped_tdl}
        E_{N_k}
            = E_{\textrm{TDL}} + C N_k^{-1},
    \end{equation}
    where $C$ is a fitting parameter.
    For lithium metal in the BCC phase, we follow Refs.~\citenum{baldereschiMeanValuePointBrillouin1973,neufeldGroundStatePropertiesMetallic2022} and shift the uniform $k$-point mesh by $\bm{k}^* = \frac{2\pi}{L} (\frac{1}{4}, \frac{1}{4}, \frac{1}{4})$ for smoother convergence to the TDL, where $L = N_k^{1/3} a$ and $a$ is the BCC lattice constant.
    Both the HF energy and the RPA and SOSEX correlation energies of BCC lithium are extrapolated to the TDL as~\cite{neufeldHighlyAccurateElectronic2023,mihmHowExchangeEnergy2023}
    \begin{equation}    \label{eq:Emetal_tdl}
        E_{N_k}
            = E_{\textrm{TDL}} + C_1 N_k^{-2/3} + C_2 N_k^{-1},
    \end{equation}
    where $C_1$ and $C_2$ are fitting parameters.

    For the benchmark of bulk solids in \cref{subsec:semiconductors_benchmark}, the lattice constant ($a_0$), bulk modulus ($B_0$), and cohesive energy ($E_{\textrm{coh}}$) are obtained by performing a series of calculations near the equilibrium lattice constant and fitting the energy--volume curve to the Birch--Murnaghan equation of state.
    All energies are extrapolated to the combined TDL and CBS limit by first obtaining the CBS results at $N_k = 3\times3\times3$ by (TZ,QZ) extrapolation and then correcting the remaining finite-size error using TDL results extrapolated from $N_k = 4\times4\times4$ and $5\times5\times5$ with the TZ basis sets, i.e.,
    \begin{equation}    \label{eq:Ecbs_tdl}
        E_{\textrm{CBS,TDL}}
            \approx E_{\textrm{CBS,}3\times3\times3}
            - E_{\textrm{TZ,}3\times3\times3}
            + E_{\textrm{TZ,TDL}}.
    \end{equation}
    The same protocol is used for BCC lithium in \cref{subsec:li_bulk}, except that (i) the CBS extrapolation is performed with a larger $4\times4\times4$ $k$-point mesh and (ii) the TDL extrapolation uses \cref{eq:Emetal_tdl} with $N_k = 5\times5\times5$, $6\times6\times6$, and $7\times7\times7$.
    For the cohesive energies, the basis set superposition error is corrected by surrounding the isolated atom with a shell of ghost atoms placed at their positions in the equilibrium crystal structure.

    The FNO-CCSD calculations in \cref{subsec:fno} use HF references at lattice constants of 3.567, 3.510, and 3.615~\AA\ for diamond, BCC Li, and face-centered cubic (FCC) Cu, respectively.
    Diamond and Li use $3\times3\times3$ $k$-point meshes with the TZ basis sets described above ($\Gamma$-centered for diamond and shifted as described above for Li).
    Cu is modeled with the four-atom conventional cell, a $\Gamma$-centered $2\times2\times2$ $k$-point mesh, and the TZ basis set.

    \section{Results and discussion}
    \label{sec:results}

    \subsection{Convergence with Cholesky vectors}
    \label{subsec:conv_chol_vec}

    \begin{figure}[t]
        \centering
        \includegraphics[width=3in]{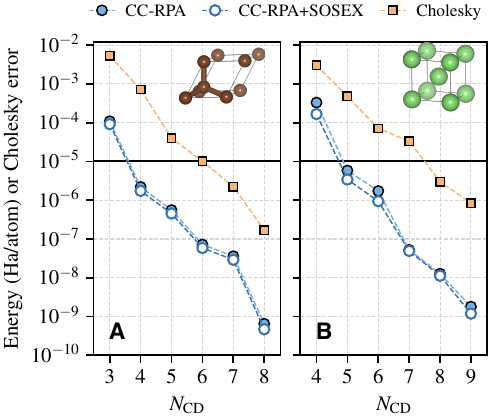}
        \caption{Convergence of the CC-RPA and CC-RPA+SOSEX correlation energies (per atom) with the number of Cholesky vectors, $N_{\textrm{CD}}$, for (A) diamond and (B) BCC lithium.
        The CC-RPA error is calculated relative to the AC-RPA correlation energy.
        For CC-RPA+SOSEX, the error of the CC-SOSEX component is calculated relative to a reference CC-SOSEX correlation energy obtained with a sufficiently large $N_{\textrm{CD}}$ (10 for diamond and 15 for lithium).
        The normalized Cholesky fitting error [\cref{eq:Cholesky_error}] is also shown.
        All calculations employ an HF reference, a $5\times5\times5$ $k$-point mesh, and the DZ basis sets.
        To enable comparison with AC-RPA, time-reversal symmetry is enforced in these calculations.
        }
        \label{fig:cd_acc}
    \end{figure}

    Our low-scaling implementation of periodic CC-RPA relies on Cholesky decomposition to factorize the orbital energy denominator [\cref{eq:cd_denom}], whose accuracy is controlled by the number of Cholesky vectors, $N_{\textrm{CD}}$.
    \Cref{fig:cd_acc} shows the error of the CC-RPA correlation energy relative to AC-RPA as a function of $N_{\textrm{CD}}$ for two solids: diamond (a semiconductor) and BCC lithium (a metal).
    For both systems, the CC-RPA energy error decays exponentially with $N_{\textrm{CD}}$.
    Using $\tau_{\textrm{CD}} = 10^{-5}$ in \cref{eq:Cholesky_error} selects $7$ and $8$ Cholesky vectors for diamond and lithium, respectively, which lead to energy errors below $10^{-7}$~Ha per atom for both systems.
    \Cref{fig:cd_acc} also shows the error of the CC-RPA+SOSEX correlation energy, where the error of the SOSEX component is calculated relative to a CC-SOSEX reference obtained with a sufficiently large $N_{\textrm{CD}}$.
    Because the CC-SOSEX correlation energy is smaller in magnitude, the error of CC-RPA+SOSEX is dominated by the RPA component and therefore closely follows that of CC-RPA.
    Overall, these results demonstrate that the factorized CC-RPA formulation achieves high energy accuracy for both semiconducting and metallic systems.

    \subsection{Computational cost}
    \label{subsec:computational_cost}

    \begin{figure}[t]
        \centering
        \includegraphics[width=3in]{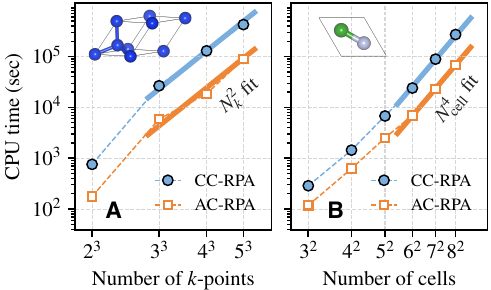}
        \caption{CPU cost of CC-RPA compared with AC-RPA for (A) bulk silicon and (B) monolayer hexagonal boron nitride (hBN).
        For silicon, the system size is increased by uniformly refining the $k$-point mesh in all three dimensions, with the solid lines showing $N_k^2$ fits obtained from the last three data points.
        For monolayer hBN, the system size is increased by enlarging the supercell in the $xy$ plane, with the solid lines showing $N_{\mathrm{cell}}^4$ fits using the last three data points.
        All calculations employ the TZ basis sets.
        }
        \label{fig:timing}
    \end{figure}

    The formal $O(N_k^2 n^4)$ cost scaling of factorized CC-RPA is verified in \cref{fig:timing} using bulk silicon and monolayer hexagonal boron nitride (hBN) as test systems.
    For bulk silicon, the unit cell is fixed while the $k$-point mesh is uniformly refined in all three dimensions, yielding the expected $O(N_k^2)$ scaling.
    For monolayer hBN, the Brillouin zone is sampled at the $\Gamma$ point, and the system size is increased by enlarging the supercell in the $xy$ plane, resulting in an $O(N_{\textrm{cell}}^4) \sim O(n^4)$ scaling.
    For comparison, the CPU times of AC-RPA calculations on the same systems are also shown in \cref{fig:timing}.
    CC-RPA and AC-RPA exhibit the same asymptotic $O(N_k^2 n^4)$ scaling, but CC-RPA has a prefactor approximately $3$--$5$ times larger than that of AC-RPA.
    This additional cost is the price for the explicit wavefunction amplitudes, which give straightforward access to beyond-RPA corrections and natural orbitals (\cref{subsec:SOSEX_SCS,subsec:FNO}).

    \subsection{Bulk properties of insulators and semiconductors}
    \label{subsec:semiconductors_benchmark}

    \begin{figure*}[t]
        \centering
        \includegraphics[width=6in]{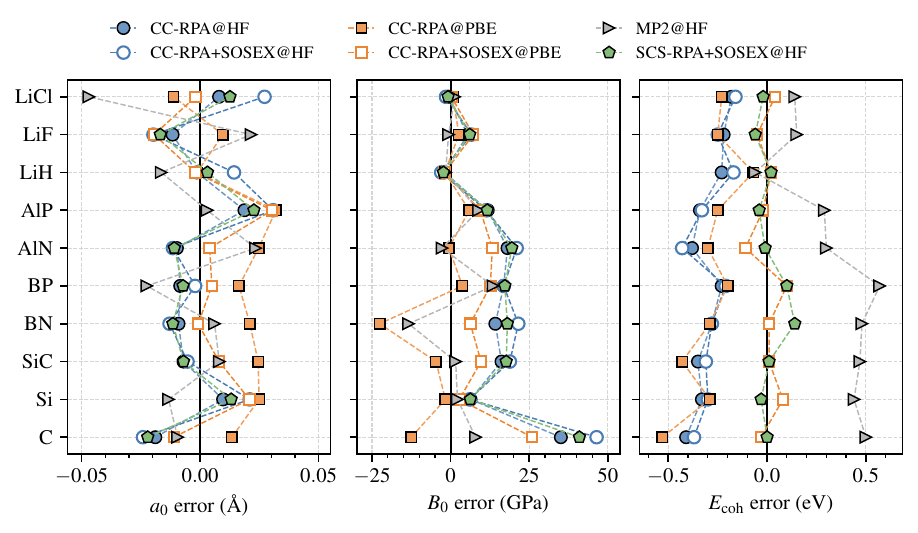}
        \caption{Errors in the lattice constant ($a_0$), bulk modulus ($B_0$), and cohesive energy ($E_{\textrm{coh}}$) of 10 insulators and semiconductors relative to experimental data~\cite{zhangPerformanceVariousDensityfunctional2018,schimkaImprovedHybridFunctional2011}, computed using CC-RPA and CC-RPA+SOSEX with both HF and PBE references and using SCS-RPA+SOSEX with the HF reference [$(c_{\textrm{OS}}, c_{\textrm{SS}}) = (1.54, 0.52)$; see \cref{subsec:scs}].
        MP2@HF results are included for comparison.}
        \label{fig:sc_benchmark}
    \end{figure*}

    \begin{table}[t]
        \centering
        \caption{Mean absolute errors (MAEs) of bulk properties computed with different mean-field and correlated methods relative to experimental reference data~\cite{zhangPerformanceVariousDensityfunctional2018,schimkaImprovedHybridFunctional2011} for the 10 insulators and semiconductors shown in \cref{fig:sc_benchmark}.}
        \label{tab:sc_benchmark}
        \begin{threeparttable}
        \begin{tabular}{lccc}
            \hline\hline
            & $a_0$ (\textrm{\AA}) & $B_0$ (GPa) & $E_{\textrm{coh}}$ (eV) \\
            \hline
            HF               & 0.061 & 14.0 & 1.55 \\
            MP2              & 0.017 &  5.4 & 0.34 \\
            CC-RPA@HF        & 0.010 & 12.7 & 0.29 \\
            CC-RPA+SOSEX@HF  & 0.017 & 15.3 & 0.28 \\
            SCS-RPA+SOSEX@HF\tnote{a} & 0.013 & 14.0 & 0.04 \\
            \hline
            PBE              & 0.043 & 12.8 & 0.15 \\
            CC-RPA@PBE       & 0.018 &  5.7 & 0.28 \\
            CC-RPA+SOSEX@PBE & 0.010 &  8.9 & 0.05 \\
            \hline
            AC-RPA@PBE (Ref.~\onlinecite{harlAssessingQualityRandom2010})\tnote{b} & 0.017 & 4.5 & 0.34 \\
            \hline\hline
        \end{tabular}
        \begin{tablenotes}
            \footnotesize\raggedright
            \item[a] $(c_{\textrm{OS}}, c_{\textrm{SS}}) = (1.54, 0.52)$; see \cref{subsec:scs}.
            \item[b] Averaged over the 7 solids available in Ref.~\onlinecite{harlAssessingQualityRandom2010}.
        \end{tablenotes}
        \end{threeparttable}
    \end{table}

    We next benchmark the performance of CC-RPA and CC-RPA+SOSEX for the bulk properties of covalent and ionic solids.
    \Cref{fig:sc_benchmark} shows the errors in the lattice constants ($a_0$), bulk moduli ($B_0$), and cohesive energies ($E_{\textrm{coh}}$) obtained using CC-RPA and CC-RPA+SOSEX with both HF and PBE references for 10 covalent and ionic solids, together with the SCS-RPA+SOSEX@HF results discussed in \cref{subsec:scs}.
    The corresponding mean absolute errors (MAEs) over all solids are summarized in \cref{tab:sc_benchmark}.
    For the PBE reference, we compare with plane-wave-based AC-RPA@PBE results available for 7 of these materials from Ref.~\onlinecite{harlAssessingQualityRandom2010} (\cref{tab:sc_benchmark}), which employed the projector augmented-wave method for the core electrons~\cite{blochlProjectorAugmentedwaveMethod1994,kresseUltrasoftPseudopotentialsProjector1999}.
    Our Gaussian-based CC-RPA@PBE results closely match the plane-wave AC-RPA@PBE results, with mean absolute differences of $0.010~\textrm{\AA}$ in $a_0$, $1.6$~GPa in $B_0$, and $0.02$~eV in $E_{\textrm{coh}}$.
    This agreement validates our implementation, including the TDL and CBS extrapolations, and confirms the high quality of the correlation-consistent Gaussian basis sets employed in this work.
    Including the SOSEX correction with the PBE reference (CC-RPA+SOSEX@PBE) slightly improves $a_0$ and modestly increases the error in $B_0$, but yields a pronounced improvement in $E_{\textrm{coh}}$:
    the MAE of $E_{\textrm{coh}}$ is reduced from $0.28$~eV for CC-RPA@PBE to $0.05$~eV for CC-RPA+SOSEX@PBE.
    This behavior is consistent with prior benchmarks of atomization energies~\cite{gruneisMakingRandomPhase2009,paierHybridFunctionalsIncluding2010} and highlights the importance of correcting the self-correlation error of the RPA correlation energy, particularly in few-electron systems~\cite{batesCommunicationRandomPhase2013}.

    To examine the dependence on the mean-field reference, \cref{fig:sc_benchmark} also shows results from CC-RPA and CC-RPA+SOSEX based on an HF reference.
    At the RPA level, switching from the PBE to the HF reference slightly improves $a_0$ and leads to a systematic overestimation of $B_0$, whereas $E_{\textrm{coh}}$ is comparatively insensitive to the choice of reference.
    Adding the SOSEX correction on top of the HF reference leaves $E_{\textrm{coh}}$ essentially unchanged but degrades $a_0$ and $B_0$.
    These observations suggest that simply including nonlocal HF exchange in the mean-field reference, as in hybrid exchange--correlation functionals~\cite{beckeDensityfunctionalThermochemistryIII1993,adamoReliableDensityFunctional1999}, does not guarantee a systematic improvement over RPA and RPA+SOSEX based on the generalized gradient approximation (GGA).

    For comparison, MP2 results (based on the HF reference) are also shown in \cref{fig:sc_benchmark} and \cref{tab:sc_benchmark}.
    MP2 achieves an accuracy comparable to that of CC-RPA@PBE for the structural properties $a_0$ and $B_0$, but it significantly overestimates $E_{\textrm{coh}}$, with an MAE of $0.34$~eV.
    This behavior is consistent with previous MP2 benchmarks~\cite{gruneisSecondorderMollerPlesset2010,goldzakAccurateThermochemistryCovalent2022} and underscores that a balanced description of extended systems requires both the screening provided by the infinite resummation of ring diagrams and exchange effects, as in RPA+SOSEX.

    \subsection{Spin-component-scaled CC-RPA+SOSEX}
    \label{subsec:scs}

    With an HF reference, adding the full SOSEX correction worsens $a_0$ and $B_0$ and leaves the large error in $E_{\textrm{coh}}$ essentially unchanged (\cref{subsec:semiconductors_benchmark}).
    This raises the question of how much of the SOSEX correction should be included, which we address with SCS-RPA+SOSEX [\cref{eq:E_SCS,eq:E_SCS_uhf}].

    \begin{figure}[t]
        \centering
        \includegraphics[width=3.3in]{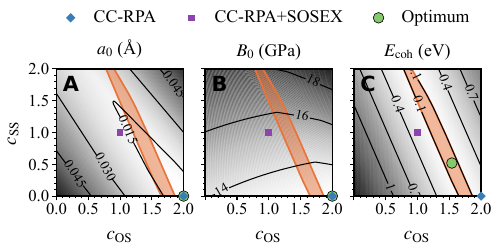}
        \caption{MAEs of (A) $a_0$, (B) $B_0$, and (C) $E_{\textrm{coh}}$ for the 10 solids in \cref{fig:sc_benchmark}, computed with SCS-RPA+SOSEX@HF as functions of the opposite-spin and same-spin scaling parameters, $c_{\textrm{OS}}$ and $c_{\textrm{SS}}$ [\cref{eq:E_SCS}].
        The square at $(1,1)$ corresponds to CC-RPA+SOSEX; the diamond at $(2,0)$ corresponds to CC-RPA for $a_0$ and $B_0$, which involve only the closed-shell solids, but not for $E_{\textrm{coh}}$, which also involves the open-shell atoms (see text).
        The circle marks the minimum in each panel (in A and B, it coincides with the CC-RPA point); the minimum of the $E_{\textrm{coh}}$ MAE, at $(1.54, 0.52)$, defines SCS-RPA+SOSEX.
        In all three panels, the orange shaded area marks the region where the MAE of $E_{\textrm{coh}}$ is below $0.1$~eV.
        }
        \label{fig:scs_fit}
    \end{figure}

    \begin{figure*}[t]
        \centering
        \includegraphics[width=6.5in]{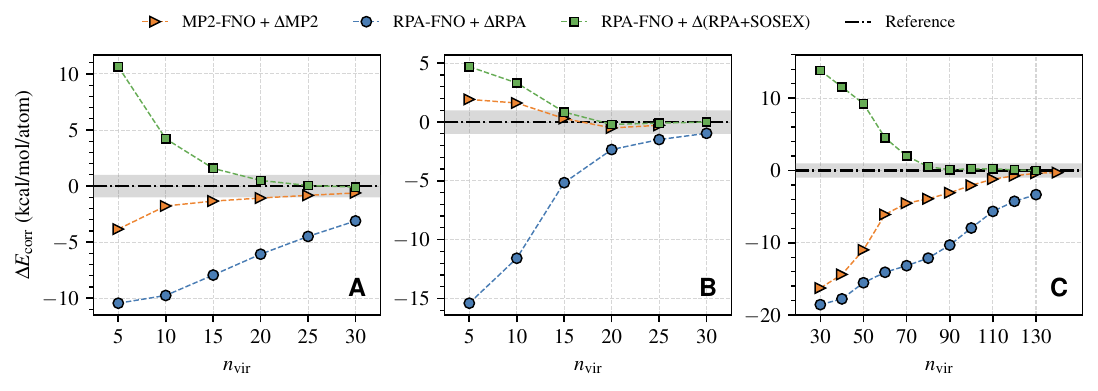}
        \caption{Deviation of the FNO-CCSD correlation energy from the reference, $\Delta E_{\textrm{corr}}$, as a function of the number of virtual NOs kept per $k$-point, $n_{\textrm{vir}}$, for (A) diamond and (B) BCC Li with $3\times3\times3$ $k$-point meshes and (C) FCC Cu with a $2\times2\times2$ $k$-point mesh, all with the TZ basis sets.
        The reference (dash-dotted line) is canonical CCSD for diamond; for Li and Cu, it is the estimated CCSD correlation energy given by RPA-FNO+$\Delta$(RPA+SOSEX) at the largest $n_{\textrm{vir}}$ (30 for Li and 130 for Cu).
        The shaded area indicates $\pm1$~kcal/mol per atom.}
        \label{fig:fno}
    \end{figure*}

    We scan $c_{\textrm{OS}}, c_{\textrm{SS}} \in [0,2]$ and evaluate the MAEs of $a_0$, $B_0$, and $E_{\textrm{coh}}$ relative to experiment for the same set of solids as in \cref{fig:sc_benchmark}.
    \Cref{fig:scs_fit} shows the results with an HF reference.
    The three properties favor different regions of the parameter space.
    The MAE of $a_0$ remains small over a broad region that includes both CC-RPA and CC-RPA+SOSEX, and the MAE of $B_0$ varies only moderately (13--18~GPa), decreasing slowly with decreasing $c_{\textrm{SS}}$.
    In contrast, $E_{\textrm{coh}}$ is highly sensitive to the scaling parameters and exhibits a narrow low-error valley that does not include CC-RPA+SOSEX.
    The MAE of $E_{\textrm{coh}}$ is minimized at $(c_{\textrm{OS}}, c_{\textrm{SS}}) = (1.54, 0.52)$, where it drops to 0.04~eV from 0.28~eV for unscaled CC-RPA+SOSEX@HF, while the MAEs of $a_0$ and $B_0$ also decrease slightly (\cref{tab:sc_benchmark}).
    The improvement in $E_{\textrm{coh}}$ is systematic across the 10 solids, as shown in \cref{fig:sc_benchmark}.

    For the closed-shell solids, this optimum amounts to leaving $E_{\textrm{c,RPA}}$ nearly unscaled [$\tfrac12(c_{\textrm{OS}} + c_{\textrm{SS}}) = 1.03$] and including about half of $E_{\textrm{c,SOSEX}}$.
    However, halving SOSEX cannot account for the improved $E_{\textrm{coh}}$, because with HF orbitals SOSEX changes $E_{\textrm{coh}}$ by only 0.01~eV on average (\cref{tab:sc_benchmark}).
    The improvement instead originates from the open-shell atoms:
    writing $c_{\textrm{OS}} = \lambda + \delta$ and $c_{\textrm{SS}} = \lambda - \delta$, the correlation energy in \cref{eq:E_SCS_uhf} becomes $\lambda E_{\textrm{c,RPA}} + c_{\textrm{SS}} E_{\textrm{c,SOSEX}} + \delta (E_{\textrm{OS}} - E_{\textrm{SS}}^{\textrm{RPA}})$,
    where $E_{\textrm{SS}}^{\textrm{RPA}}$ is the RPA part of $E_{\textrm{SS}}$; the last term vanishes for closed-shell systems but not for atoms with unpaired electrons.
    Using the cohesive energies in Table~S3 of the supplementary material, we find that about $0.26$~eV of the average $0.29$~eV increase in $E_{\textrm{coh}}$ from CC-RPA+SOSEX@HF to SCS-RPA+SOSEX@HF arises from this atomic term ($\delta = 0.51$), 0.04~eV from the RPA scaling, and $-0.01$~eV from SOSEX.
    Since this term increases $E_{\textrm{coh}}$ for all 10 solids, the same-spin RPA correlation energy of the atoms exceeds the opposite-spin one in magnitude, and SCS mainly reduces the magnitude of the atomic correlation energies by down-weighting it.
    This is consistent with the known deficiency of RPA for processes that change the number of electron pairs, such as atomization, which has been attributed largely to the self-correlation of same-spin electrons~\cite{eshuisElectronCorrelationMethods2012,batesCommunicationRandomPhase2013}.
    SOSEX removes the one-electron self-correlation but, with HF orbitals, does not correct this imbalance, in line with its mixed performance for molecular atomization energies~\cite{batesCommunicationRandomPhase2013}.
    The same mechanism underlies the SCS-dRPA75 method of Mezei \textit{et al.}, which improves atomization energies by imposing $c_{\textrm{SS}} = 2 - c_{\textrm{OS}}$, so that only open-shell species are affected, with $(c_{\textrm{OS}}, c_{\textrm{SS}}) = (1.5, 0.5)$~\cite{mezeiConstructionSpinComponentScaled2017}; our unconstrained optimum nearly satisfies the same constraint ($c_{\textrm{OS}} + c_{\textrm{SS}} = 2.06$).

    \subsection{Bulk properties of BCC lithium}
    \label{subsec:li_bulk}

    As a proof of concept for metals, we apply CC-RPA, CC-RPA+SOSEX, and SCS-RPA+SOSEX to BCC Li, using the TDL and CBS extrapolations for metals described in \cref{sec:comp_details}.
    The performance of RPA for simple metals has been established previously with plane-wave AC-RPA~\cite{harlAssessingQualityRandom2010,schimkaLatticeConstantsCohesive2013}; our aim here is to show that periodic CC-RPA can be converged to the TDL for a metal and to test whether the SCS parameters determined for the gapped solids transfer to a metal.

    The results are listed in \cref{tab:li}.
    CC-RPA@HF gives a lattice constant and bulk modulus close to those of CCSD~\cite{neufeldGroundStatePropertiesMetallic2022} and in good agreement with experiment.
    As for the gapped solids, adding the full SOSEX correction on top of the HF reference worsens both $a_0$ and $B_0$.
    Both CC-RPA and CC-RPA+SOSEX underestimate $E_{\textrm{coh}}$ by about 0.36~eV, somewhat more than CCSD (0.27~eV); for CCSD, about half of this error is recovered by including triple excitations~\cite{neufeldHighlyAccurateElectronic2023}.
    SCS-RPA+SOSEX, with the parameters fitted to the gapped solids, reduces the $E_{\textrm{coh}}$ error to 0.20~eV, smaller than that of CCSD, while giving $a_0$ and $B_0$ between those of CC-RPA and CC-RPA+SOSEX.

    \begin{table}[!htb]
        \centering
        \caption{Lattice constant ($a_0$), bulk modulus ($B_0$), and cohesive energy ($E_{\textrm{coh}}$) of BCC Li at the TDL and CBS limit.
        SCS-RPA+SOSEX uses the parameters $(c_{\textrm{OS}}, c_{\textrm{SS}}) = (1.54, 0.52)$ fitted to the gapped solids (\cref{subsec:scs}).
        CCSD and CCSDT results and zero-point-corrected experimental values are taken from Refs.~\citenum{neufeldGroundStatePropertiesMetallic2022} and~\citenum{neufeldHighlyAccurateElectronic2023}.}
        \label{tab:li}
        \begin{tabular}{lccc}
            \hline\hline
            & $a_0$ (\AA) & $B_0$ (GPa) & $E_{\textrm{coh}}$ (eV) \\
            \hline
            HF              & 3.69 & 11.8 & 0.53 \\
            CC-RPA@HF       & 3.49 & 12.1 & 1.29 \\
            CC-RPA+SOSEX@HF & 3.54 & 11.2 & 1.30 \\
            SCS-RPA+SOSEX@HF & 3.51 & 11.7 & 1.46 \\
            \hline
            CCSD (Ref.~\citenum{neufeldGroundStatePropertiesMetallic2022})  & 3.48 & 12.9 & 1.39 \\
            CCSDT (Ref.~\citenum{neufeldHighlyAccurateElectronic2023})      & 3.47 & 13.2 & 1.52 \\
            Expt.           & 3.45 & 13.3 & 1.66 \\
            \hline\hline
        \end{tabular}
    \end{table}

    \begin{figure}[!tb]
        \centering
        \includegraphics[width=3in]{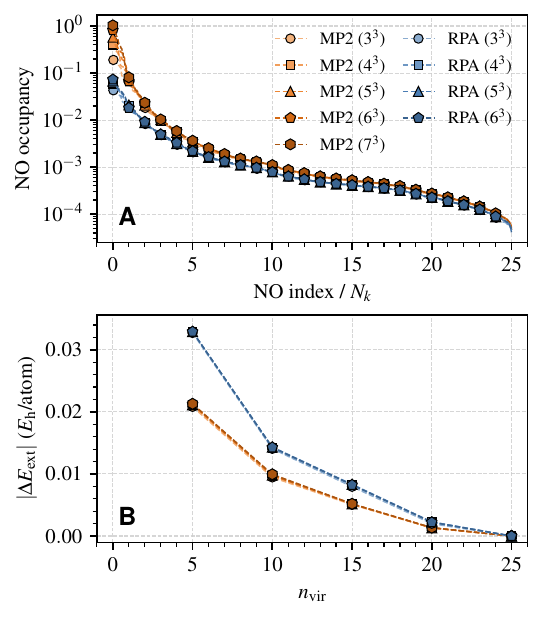}
        \caption{(A) Occupancies of the virtual NOs of BCC Li obtained from the MP2 and CC-RPA density matrices, plotted against the NO index divided by $N_k$.
        (B) Magnitude of the $\Delta$MP2 and $\Delta$RPA external corrections, $|\Delta E_{\textrm{ext}}|$, as a function of the number of virtual NOs kept per $k$-point, $n_{\textrm{vir}}$.
        Results are shown for $3\times3\times3$ to $7\times7\times7$ (MP2) and $3\times3\times3$ to $6\times6\times6$ (CC-RPA) $k$-point meshes with the DZ basis set, for which the full virtual space contains 25 orbitals per $k$-point.
        }
        \label{fig:no_occ}
    \end{figure}

    \subsection{RPA-based FNO-CCSD for semiconductors and metals}
    \label{subsec:fno}

    Because MP2 diverges for metals in the TDL whereas RPA remains finite, RPA-based NOs (\cref{subsec:FNO}) may be expected to offer a practical advantage over the commonly used MP2-based NOs for accelerating periodic CCSD calculations, especially for metals.
    To test this, we consider three solids: diamond, a semiconductor; BCC Li, a simple metal; and FCC Cu, a transition metal.
    For each solid, we compare MP2- and RPA-based FNO-CCSD with the same number of virtual NOs, $n_{\textrm{vir}}$, kept at every $k$-point.
    The error due to the truncated virtual space is corrected by an external correction, defined as the difference between the MP2, RPA, or RPA+SOSEX correlation energies evaluated in the full and in the truncated virtual spaces.
    We denote the resulting schemes by MP2-FNO+$\Delta$MP2, RPA-FNO+$\Delta$RPA, and RPA-FNO+$\Delta$(RPA+SOSEX), respectively.

    \Cref{fig:fno} shows the convergence of the FNO-CCSD correlation energy obtained using the three corrected schemes with $n_{\textrm{vir}}$.
    RPA-FNO+$\Delta$RPA converges slowly from below, substantially overestimating the magnitude of the correlation energy for small $n_{\textrm{vir}}$.
    This reflects the self-correlation error of RPA, which inflates the correlation energy recovered from the discarded virtual space.
    Including SOSEX in the external correction largely removes this error: RPA-FNO+$\Delta$(RPA+SOSEX) converges mostly from above and enters the $\pm1$~kcal/mol window at $n_{\textrm{vir}} = 20$, 15, and 80 for diamond, Li, and Cu, respectively, compared with $n_{\textrm{vir}} = 25$, 15, and 120 for MP2-FNO+$\Delta$MP2.
    Overall, the two schemes perform similarly: RPA-FNO+$\Delta$(RPA+SOSEX) reaches the $\pm1$~kcal/mol window slightly earlier, whereas MP2-FNO+$\Delta$MP2 has smaller errors for the smallest $n_{\textrm{vir}}$ in diamond and Li.
    MP2- and RPA-based FNO-CCSD therefore differ mainly in how the discarded virtual space is corrected, rather than in the NOs themselves.

    The decent performance of MP2-FNO+$\Delta$MP2 for the metals Li and Cu raises the question of whether MP2-based FNO-CCSD eventually breaks down for metals as the TDL is approached, given that MP2 itself diverges.
    Because FNO-CCSD calculations with denser $k$-point meshes are prohibitively expensive, we address this question by examining how the NO occupancies and the external corrections at fixed $n_{\textrm{vir}}$ change with the $k$-point mesh for BCC Li, using the DZ basis set (\cref{fig:no_occ}).
    As the $k$-point mesh is refined, the MP2 occupancies of the leading NOs grow rapidly, from 0.19 at $3\times3\times3$ to 1.03 at $7\times7\times7$, a direct manifestation of the divergence of the MP2 amplitudes as the TDL is approached.
    In contrast, the corresponding RPA occupancies remain small (0.043--0.073) and change only weakly from $3\times3\times3$ to $6\times6\times6$, as expected for a theory that remains finite in the TDL.
    However, the divergence of MP2 is confined to the leading NOs, about one per $k$-point (4\% of the virtual space); beyond them, the MP2 occupancy spectrum is essentially independent of the $k$-point mesh and runs nearly parallel to the RPA spectrum (\cref{fig:no_occ}A).
    Because any practical truncation retains these leading NOs, both the $\Delta$MP2 and the $\Delta$RPA corrections at fixed $n_{\textrm{vir}}$ are essentially independent of the $k$-point mesh (\cref{fig:no_occ}B), with $\Delta$RPA consistently larger in magnitude, in line with the overestimated correlation energies of RPA-FNO+$\Delta$RPA in \cref{fig:fno}.
    Therefore, as long as a fixed number of NOs is kept per $k$-point, so that the total number of retained NOs grows linearly with $N_k$, the divergent part of MP2 resides in the leading NOs, which are treated at the CCSD level, and the MP2-based external correction remains finite.


    \section{Conclusion}
    \label{sec:conclusion}

    In this work, we have presented an efficient implementation of periodic CC-RPA based on density fitting and Cholesky decomposition of the orbital energy denominators, which reduces the CPU and memory costs to $O(N_k^2 n^4)$ and $O(N_k^2 n^3)$, respectively.
    The SOSEX correction and RPA natural orbitals are obtained from the converged amplitudes in a single non-iterative step at roughly the cost of a DF-MP2 calculation.
    Fewer than ten Cholesky vectors suffice for an accuracy better than $10^{-6}$~Ha per atom, and the method exhibits the same asymptotic scaling as AC-RPA with a moderately larger prefactor, in exchange for explicit access to the wavefunction amplitudes.
    For 10 insulators and semiconductors, CC-RPA@PBE closely reproduces plane-wave AC-RPA@PBE results, and CC-RPA+SOSEX@PBE yields the most accurate cohesive energies, reducing their MAE to $0.05$~eV.
    With an HF reference, in contrast, the full SOSEX correction degrades the structural properties and barely changes the cohesive energies, whereas spin-component scaling reduces the cohesive-energy MAE to $0.04$~eV, mainly by down-weighting the same-spin RPA correlation of the open-shell atoms, similar to SCS-dRPA75 for molecules.
    For BCC Li, CC-RPA@HF gives a lattice constant and bulk modulus close to CCSD and experiment, adding SOSEX again worsens both, and SCS-RPA+SOSEX with the parameters transferred from the gapped solids reduces the cohesive-energy error to 0.20~eV.

    The explicit amplitudes also enable RPA-based natural orbitals.
    In FNO-CCSD calculations of diamond, Li, and Cu, RPA- and MP2-based NOs span nearly the same active spaces, and the two approaches perform similarly once the RPA-based correction for the discarded virtual space includes SOSEX; with the RPA correction alone, convergence is slow owing to the self-correlation error of RPA.
    For BCC Li, the leading MP2 natural-orbital occupancies grow rapidly as the $k$-point mesh is refined, reflecting the divergence of MP2 for metals, whereas the RPA occupancies remain well behaved.
    Because this divergence is confined to orbitals retained in any practical truncation, the MP2 correction for the discarded virtual space at a fixed number of NOs per $k$-point is essentially independent of the $k$-point mesh, which explains why MP2-based FNO-CCSD remains reliable for metals.
    Periodic CC-RPA thus provides a practical route to beyond-RPA energies and a TDL-convergent reference for analyzing natural-orbital-based approximations to coupled-cluster theory for metals.

    \section*{Supplementary Material}
    See the supplementary material for the availability of the basis set data, the lattice constants, bulk moduli, and cohesive energies of the individual solids summarized in \cref{tab:sc_benchmark}, and the FNO-CCSD correlation energies underlying \cref{fig:fno}, including the uncorrected MP2- and RPA-based FNO-CCSD results.

    \section*{Conflict of interest}
    The authors have no conflicts to disclose.

    \section*{Acknowledgments}

    This work is supported by the National Science Foundation under Grant No.~CHE-2543461.
    We acknowledge computing resources provided by the Division of Information Technology at the University of Maryland, College Park.

    \section*{Data Availability}
    The data that support the findings of this study are available within the article and its supplementary material.
    Additional data are available from the corresponding author upon reasonable request.

    \bibliography{refs}

\begin{thebibliography}{77}%
\makeatletter
\providecommand \@ifxundefined [1]{%
 \@ifx{#1\undefined}
}%
\providecommand \@ifnum [1]{%
 \ifnum #1\expandafter \@firstoftwo
 \else \expandafter \@secondoftwo
 \fi
}%
\providecommand \@ifx [1]{%
 \ifx #1\expandafter \@firstoftwo
 \else \expandafter \@secondoftwo
 \fi
}%
\providecommand \natexlab [1]{#1}%
\providecommand \enquote  [1]{``#1''}%
\providecommand \bibnamefont  [1]{#1}%
\providecommand \bibfnamefont [1]{#1}%
\providecommand \citenamefont [1]{#1}%
\providecommand \href@noop [0]{\@secondoftwo}%
\providecommand \href [0]{\begingroup \@sanitize@url \@href}%
\providecommand \@href[1]{\@@startlink{#1}\@@href}%
\providecommand \@@href[1]{\endgroup#1\@@endlink}%
\providecommand \@sanitize@url [0]{\catcode `\\12\catcode `\$12\catcode
  `\&12\catcode `\#12\catcode `\^12\catcode `\_12\catcode `\%12\relax}%
\providecommand \@@startlink[1]{}%
\providecommand \@@endlink[0]{}%
\providecommand \url  [0]{\begingroup\@sanitize@url \@url }%
\providecommand \@url [1]{\endgroup\@href {#1}{\urlprefix }}%
\providecommand \urlprefix  [0]{URL }%
\providecommand \Eprint [0]{\href }%
\providecommand \doibase [0]{http://dx.doi.org/}%
\providecommand \selectlanguage [0]{\@gobble}%
\providecommand \bibinfo  [0]{\@secondoftwo}%
\providecommand \bibfield  [0]{\@secondoftwo}%
\providecommand \translation [1]{[#1]}%
\providecommand \BibitemOpen [0]{}%
\providecommand \bibitemStop [0]{}%
\providecommand \bibitemNoStop [0]{.\EOS\space}%
\providecommand \EOS [0]{\spacefactor3000\relax}%
\providecommand \BibitemShut  [1]{\csname bibitem#1\endcsname}%
\let\auto@bib@innerbib\@empty
\bibitem [{\citenamefont {Ren}\ \emph {et~al.}(2012{\natexlab{a}})\citenamefont
  {Ren}, \citenamefont {Rinke}, \citenamefont {Joas},\ and\ \citenamefont
  {Scheffler}}]{renRandomphaseApproximationIts2012}%
  \BibitemOpen
  \bibfield  {author} {\bibinfo {author} {\bibfnamefont {X.}~\bibnamefont
  {Ren}}, \bibinfo {author} {\bibfnamefont {P.}~\bibnamefont {Rinke}}, \bibinfo
  {author} {\bibfnamefont {C.}~\bibnamefont {Joas}}, \ and\ \bibinfo {author}
  {\bibfnamefont {M.}~\bibnamefont {Scheffler}},\ }\href {\doibase
  10.1007/s10853-012-6570-4} {\bibfield  {journal} {\bibinfo  {journal}
  {Journal of Materials Science}\ }\textbf {\bibinfo {volume} {47}},\ \bibinfo
  {pages} {7447} (\bibinfo {year} {2012}{\natexlab{a}})},\ \Eprint
  {http://arxiv.org/abs/1203.5536} {arXiv:1203.5536 [cond-mat]} \BibitemShut
  {NoStop}%
\bibitem [{\citenamefont {Eshuis}, \citenamefont {Bates},\ and\ \citenamefont
  {Furche}(2012)}]{eshuisElectronCorrelationMethods2012}%
  \BibitemOpen
  \bibfield  {author} {\bibinfo {author} {\bibfnamefont {H.}~\bibnamefont
  {Eshuis}}, \bibinfo {author} {\bibfnamefont {J.~E.}\ \bibnamefont {Bates}}, \
  and\ \bibinfo {author} {\bibfnamefont {F.}~\bibnamefont {Furche}},\ }\href
  {\doibase 10.1007/s00214-011-1084-8} {\bibfield  {journal} {\bibinfo
  {journal} {Theoretical Chemistry Accounts}\ }\textbf {\bibinfo {volume}
  {131}},\ \bibinfo {pages} {1084} (\bibinfo {year} {2012})}\BibitemShut
  {NoStop}%
\bibitem [{\citenamefont {{Gell-Mann}}\ and\ \citenamefont
  {Brueckner}(1957)}]{gell-mannCorrelationEnergyElectron1957}%
  \BibitemOpen
  \bibfield  {author} {\bibinfo {author} {\bibfnamefont {M.}~\bibnamefont
  {{Gell-Mann}}}\ and\ \bibinfo {author} {\bibfnamefont {K.~A.}\ \bibnamefont
  {Brueckner}},\ }\href {\doibase 10.1103/PhysRev.106.364} {\bibfield
  {journal} {\bibinfo  {journal} {Physical Review}\ }\textbf {\bibinfo {volume}
  {106}},\ \bibinfo {pages} {364} (\bibinfo {year} {1957})}\BibitemShut
  {NoStop}%
\bibitem [{\citenamefont {Shepherd}\ and\ \citenamefont
  {Gr{\"u}neis}(2013)}]{shepherdManyBodyQuantumChemistry2013}%
  \BibitemOpen
  \bibfield  {author} {\bibinfo {author} {\bibfnamefont {J.~J.}\ \bibnamefont
  {Shepherd}}\ and\ \bibinfo {author} {\bibfnamefont {A.}~\bibnamefont
  {Gr{\"u}neis}},\ }\href {\doibase 10.1103/PhysRevLett.110.226401} {\bibfield
  {journal} {\bibinfo  {journal} {Physical Review Letters}\ }\textbf {\bibinfo
  {volume} {110}},\ \bibinfo {pages} {226401} (\bibinfo {year}
  {2013})}\BibitemShut {NoStop}%
\bibitem [{\citenamefont {Harl}\ and\ \citenamefont
  {Kresse}(2009)}]{harlAccurateBulkProperties2009}%
  \BibitemOpen
  \bibfield  {author} {\bibinfo {author} {\bibfnamefont {J.}~\bibnamefont
  {Harl}}\ and\ \bibinfo {author} {\bibfnamefont {G.}~\bibnamefont {Kresse}},\
  }\href {\doibase 10.1103/PhysRevLett.103.056401} {\bibfield  {journal}
  {\bibinfo  {journal} {Physical Review Letters}\ }\textbf {\bibinfo {volume}
  {103}},\ \bibinfo {pages} {056401} (\bibinfo {year} {2009})}\BibitemShut
  {NoStop}%
\bibitem [{\citenamefont {Harl}, \citenamefont {Schimka},\ and\ \citenamefont
  {Kresse}(2010)}]{harlAssessingQualityRandom2010}%
  \BibitemOpen
  \bibfield  {author} {\bibinfo {author} {\bibfnamefont {J.}~\bibnamefont
  {Harl}}, \bibinfo {author} {\bibfnamefont {L.}~\bibnamefont {Schimka}}, \
  and\ \bibinfo {author} {\bibfnamefont {G.}~\bibnamefont {Kresse}},\ }\href
  {\doibase 10.1103/PhysRevB.81.115126} {\bibfield  {journal} {\bibinfo
  {journal} {Physical Review B}\ }\textbf {\bibinfo {volume} {81}},\ \bibinfo
  {pages} {115126} (\bibinfo {year} {2010})}\BibitemShut {NoStop}%
\bibitem [{\citenamefont {Schimka}\ \emph {et~al.}(2010)\citenamefont
  {Schimka}, \citenamefont {Harl}, \citenamefont {Stroppa}, \citenamefont
  {Gr{\"u}neis}, \citenamefont {Marsman}, \citenamefont {Mittendorfer},\ and\
  \citenamefont {Kresse}}]{schimkaAccurateSurfaceAdsorption2010}%
  \BibitemOpen
  \bibfield  {author} {\bibinfo {author} {\bibfnamefont {L.}~\bibnamefont
  {Schimka}}, \bibinfo {author} {\bibfnamefont {J.}~\bibnamefont {Harl}},
  \bibinfo {author} {\bibfnamefont {A.}~\bibnamefont {Stroppa}}, \bibinfo
  {author} {\bibfnamefont {A.}~\bibnamefont {Gr{\"u}neis}}, \bibinfo {author}
  {\bibfnamefont {M.}~\bibnamefont {Marsman}}, \bibinfo {author} {\bibfnamefont
  {F.}~\bibnamefont {Mittendorfer}}, \ and\ \bibinfo {author} {\bibfnamefont
  {G.}~\bibnamefont {Kresse}},\ }\href {\doibase 10.1038/nmat2806} {\bibfield
  {journal} {\bibinfo  {journal} {Nature Materials}\ }\textbf {\bibinfo
  {volume} {9}},\ \bibinfo {pages} {741} (\bibinfo {year} {2010})}\BibitemShut
  {NoStop}%
\bibitem [{\citenamefont {Langreth}\ and\ \citenamefont
  {Perdew}(1977)}]{langrethExchangecorrelationEnergyMetallic1977}%
  \BibitemOpen
  \bibfield  {author} {\bibinfo {author} {\bibfnamefont {D.~C.}\ \bibnamefont
  {Langreth}}\ and\ \bibinfo {author} {\bibfnamefont {J.~P.}\ \bibnamefont
  {Perdew}},\ }\href {\doibase 10.1103/PhysRevB.15.2884} {\bibfield  {journal}
  {\bibinfo  {journal} {Physical Review B}\ }\textbf {\bibinfo {volume} {15}},\
  \bibinfo {pages} {2884} (\bibinfo {year} {1977})}\BibitemShut {NoStop}%
\bibitem [{\citenamefont {Gunnarsson}\ and\ \citenamefont
  {Lundqvist}(1976)}]{gunnarssonExchangeCorrelationAtoms1976}%
  \BibitemOpen
  \bibfield  {author} {\bibinfo {author} {\bibfnamefont {O.}~\bibnamefont
  {Gunnarsson}}\ and\ \bibinfo {author} {\bibfnamefont {B.~I.}\ \bibnamefont
  {Lundqvist}},\ }\href {\doibase 10.1103/PhysRevB.13.4274} {\bibfield
  {journal} {\bibinfo  {journal} {Physical Review B}\ }\textbf {\bibinfo
  {volume} {13}},\ \bibinfo {pages} {4274} (\bibinfo {year}
  {1976})}\BibitemShut {NoStop}%
\bibitem [{\citenamefont {Furche}(2001)}]{furcheMolecularTestsRandom2001}%
  \BibitemOpen
  \bibfield  {author} {\bibinfo {author} {\bibfnamefont {F.}~\bibnamefont
  {Furche}},\ }\href {\doibase 10.1103/PhysRevB.64.195120} {\bibfield
  {journal} {\bibinfo  {journal} {Physical Review B}\ }\textbf {\bibinfo
  {volume} {64}},\ \bibinfo {pages} {195120} (\bibinfo {year}
  {2001})}\BibitemShut {NoStop}%
\bibitem [{\citenamefont {Furche}(2008)}]{furcheDevelopingRandomPhase2008}%
  \BibitemOpen
  \bibfield  {author} {\bibinfo {author} {\bibfnamefont {F.}~\bibnamefont
  {Furche}},\ }\href {\doibase 10.1063/1.2977789} {\bibfield  {journal}
  {\bibinfo  {journal} {The Journal of Chemical Physics}\ }\textbf {\bibinfo
  {volume} {129}},\ \bibinfo {pages} {114105} (\bibinfo {year}
  {2008})}\BibitemShut {NoStop}%
\bibitem [{\citenamefont {Eshuis}, \citenamefont {Yarkony},\ and\ \citenamefont
  {Furche}(2010)}]{eshuisFastComputationMolecular2010}%
  \BibitemOpen
  \bibfield  {author} {\bibinfo {author} {\bibfnamefont {H.}~\bibnamefont
  {Eshuis}}, \bibinfo {author} {\bibfnamefont {J.}~\bibnamefont {Yarkony}}, \
  and\ \bibinfo {author} {\bibfnamefont {F.}~\bibnamefont {Furche}},\ }\href
  {\doibase 10.1063/1.3442749} {\bibfield  {journal} {\bibinfo  {journal} {The
  Journal of Chemical Physics}\ }\textbf {\bibinfo {volume} {132}},\ \bibinfo
  {pages} {234114} (\bibinfo {year} {2010})}\BibitemShut {NoStop}%
\bibitem [{\citenamefont {Ren}\ \emph {et~al.}(2012{\natexlab{b}})\citenamefont
  {Ren}, \citenamefont {Rinke}, \citenamefont {Blum}, \citenamefont
  {Wieferink}, \citenamefont {Tkatchenko}, \citenamefont {Sanfilippo},
  \citenamefont {Reuter},\ and\ \citenamefont
  {Scheffler}}]{renResolutionofidentityApproachHartree2012}%
  \BibitemOpen
  \bibfield  {author} {\bibinfo {author} {\bibfnamefont {X.}~\bibnamefont
  {Ren}}, \bibinfo {author} {\bibfnamefont {P.}~\bibnamefont {Rinke}}, \bibinfo
  {author} {\bibfnamefont {V.}~\bibnamefont {Blum}}, \bibinfo {author}
  {\bibfnamefont {J.}~\bibnamefont {Wieferink}}, \bibinfo {author}
  {\bibfnamefont {A.}~\bibnamefont {Tkatchenko}}, \bibinfo {author}
  {\bibfnamefont {A.}~\bibnamefont {Sanfilippo}}, \bibinfo {author}
  {\bibfnamefont {K.}~\bibnamefont {Reuter}}, \ and\ \bibinfo {author}
  {\bibfnamefont {M.}~\bibnamefont {Scheffler}},\ }\href {\doibase
  10.1088/1367-2630/14/5/053020} {\bibfield  {journal} {\bibinfo  {journal}
  {New Journal of Physics}\ }\textbf {\bibinfo {volume} {14}},\ \bibinfo
  {pages} {053020} (\bibinfo {year} {2012}{\natexlab{b}})}\BibitemShut
  {NoStop}%
\bibitem [{\citenamefont {Nguyen}\ and\ \citenamefont
  {De~Gironcoli}(2009)}]{nguyenEfficientCalculationExact2009}%
  \BibitemOpen
  \bibfield  {author} {\bibinfo {author} {\bibfnamefont {H.-V.}\ \bibnamefont
  {Nguyen}}\ and\ \bibinfo {author} {\bibfnamefont {S.}~\bibnamefont
  {De~Gironcoli}},\ }\href {\doibase 10.1103/PhysRevB.79.205114} {\bibfield
  {journal} {\bibinfo  {journal} {Physical Review B}\ }\textbf {\bibinfo
  {volume} {79}},\ \bibinfo {pages} {205114} (\bibinfo {year}
  {2009})}\BibitemShut {NoStop}%
\bibitem [{\citenamefont {Yeh}\ and\ \citenamefont
  {Morales}(2023)}]{yehLowScalingAlgorithmRandom2023}%
  \BibitemOpen
  \bibfield  {author} {\bibinfo {author} {\bibfnamefont {C.-N.}\ \bibnamefont
  {Yeh}}\ and\ \bibinfo {author} {\bibfnamefont {M.~A.}\ \bibnamefont
  {Morales}},\ }\href {\doibase 10.1021/acs.jctc.3c00615} {\bibfield  {journal}
  {\bibinfo  {journal} {Journal of Chemical Theory and Computation}\ }\textbf
  {\bibinfo {volume} {19}},\ \bibinfo {pages} {6197} (\bibinfo {year}
  {2023})}\BibitemShut {NoStop}%
\bibitem [{\citenamefont {Scuseria}, \citenamefont {Henderson},\ and\
  \citenamefont {Sorensen}(2008)}]{scuseriaGroundStateCorrelation2008}%
  \BibitemOpen
  \bibfield  {author} {\bibinfo {author} {\bibfnamefont {G.~E.}\ \bibnamefont
  {Scuseria}}, \bibinfo {author} {\bibfnamefont {T.~M.}\ \bibnamefont
  {Henderson}}, \ and\ \bibinfo {author} {\bibfnamefont {D.~C.}\ \bibnamefont
  {Sorensen}},\ }\href {\doibase 10.1063/1.3043729} {\bibfield  {journal}
  {\bibinfo  {journal} {The Journal of Chemical Physics}\ }\textbf {\bibinfo
  {volume} {129}},\ \bibinfo {pages} {231101} (\bibinfo {year}
  {2008})}\BibitemShut {NoStop}%
\bibitem [{\citenamefont
  {Freeman}(1977)}]{freemanCoupledclusterExpansionApplied1977}%
  \BibitemOpen
  \bibfield  {author} {\bibinfo {author} {\bibfnamefont {D.~L.}\ \bibnamefont
  {Freeman}},\ }\href {\doibase 10.1103/PhysRevB.15.5512} {\bibfield  {journal}
  {\bibinfo  {journal} {Physical Review B}\ }\textbf {\bibinfo {volume} {15}},\
  \bibinfo {pages} {5512} (\bibinfo {year} {1977})}\BibitemShut {NoStop}%
\bibitem [{\citenamefont {Gr{\"u}neis}\ \emph {et~al.}(2009)\citenamefont
  {Gr{\"u}neis}, \citenamefont {Marsman}, \citenamefont {Harl}, \citenamefont
  {Schimka},\ and\ \citenamefont {Kresse}}]{gruneisMakingRandomPhase2009}%
  \BibitemOpen
  \bibfield  {author} {\bibinfo {author} {\bibfnamefont {A.}~\bibnamefont
  {Gr{\"u}neis}}, \bibinfo {author} {\bibfnamefont {M.}~\bibnamefont
  {Marsman}}, \bibinfo {author} {\bibfnamefont {J.}~\bibnamefont {Harl}},
  \bibinfo {author} {\bibfnamefont {L.}~\bibnamefont {Schimka}}, \ and\
  \bibinfo {author} {\bibfnamefont {G.}~\bibnamefont {Kresse}},\ }\href
  {\doibase 10.1063/1.3250347} {\bibfield  {journal} {\bibinfo  {journal} {The
  Journal of Chemical Physics}\ }\textbf {\bibinfo {volume} {131}},\ \bibinfo
  {pages} {154115} (\bibinfo {year} {2009})}\BibitemShut {NoStop}%
\bibitem [{\citenamefont {He{\ss}elmann}\ and\ \citenamefont
  {G{\"o}rling}(2011)}]{hesselmannCorrectDescriptionBond2011}%
  \BibitemOpen
  \bibfield  {author} {\bibinfo {author} {\bibfnamefont {A.}~\bibnamefont
  {He{\ss}elmann}}\ and\ \bibinfo {author} {\bibfnamefont {A.}~\bibnamefont
  {G{\"o}rling}},\ }\href {\doibase 10.1103/PhysRevLett.106.093001} {\bibfield
  {journal} {\bibinfo  {journal} {Physical Review Letters}\ }\textbf {\bibinfo
  {volume} {106}},\ \bibinfo {pages} {093001} (\bibinfo {year}
  {2011})}\BibitemShut {NoStop}%
\bibitem [{\citenamefont {Ren}\ \emph {et~al.}(2013)\citenamefont {Ren},
  \citenamefont {Rinke}, \citenamefont {Scuseria},\ and\ \citenamefont
  {Scheffler}}]{renRenormalizedSecondorderPerturbation2013}%
  \BibitemOpen
  \bibfield  {author} {\bibinfo {author} {\bibfnamefont {X.}~\bibnamefont
  {Ren}}, \bibinfo {author} {\bibfnamefont {P.}~\bibnamefont {Rinke}}, \bibinfo
  {author} {\bibfnamefont {G.~E.}\ \bibnamefont {Scuseria}}, \ and\ \bibinfo
  {author} {\bibfnamefont {M.}~\bibnamefont {Scheffler}},\ }\href {\doibase
  10.1103/PhysRevB.88.035120} {\bibfield  {journal} {\bibinfo  {journal}
  {Physical Review B}\ }\textbf {\bibinfo {volume} {88}},\ \bibinfo {pages}
  {035120} (\bibinfo {year} {2013})}\BibitemShut {NoStop}%
\bibitem [{\citenamefont {Bates}\ and\ \citenamefont
  {Furche}(2013)}]{batesCommunicationRandomPhase2013}%
  \BibitemOpen
  \bibfield  {author} {\bibinfo {author} {\bibfnamefont {J.~E.}\ \bibnamefont
  {Bates}}\ and\ \bibinfo {author} {\bibfnamefont {F.}~\bibnamefont {Furche}},\
  }\href {\doibase 10.1063/1.4827254} {\bibfield  {journal} {\bibinfo
  {journal} {The Journal of Chemical Physics}\ }\textbf {\bibinfo {volume}
  {139}},\ \bibinfo {pages} {171103} (\bibinfo {year} {2013})}\BibitemShut
  {NoStop}%
\bibitem [{\citenamefont {Chen}\ \emph {et~al.}(2017)\citenamefont {Chen},
  \citenamefont {Voora}, \citenamefont {Agee}, \citenamefont {Balasubramani},\
  and\ \citenamefont {Furche}}]{chenRandomPhaseApproximationMethods2017}%
  \BibitemOpen
  \bibfield  {author} {\bibinfo {author} {\bibfnamefont {G.~P.}\ \bibnamefont
  {Chen}}, \bibinfo {author} {\bibfnamefont {V.~K.}\ \bibnamefont {Voora}},
  \bibinfo {author} {\bibfnamefont {M.~M.}\ \bibnamefont {Agee}}, \bibinfo
  {author} {\bibfnamefont {S.~G.}\ \bibnamefont {Balasubramani}}, \ and\
  \bibinfo {author} {\bibfnamefont {F.}~\bibnamefont {Furche}},\ }\href
  {\doibase 10.1146/annurev-physchem-040215-112308} {\bibfield  {journal}
  {\bibinfo  {journal} {Annual Review of Physical Chemistry}\ }\textbf
  {\bibinfo {volume} {68}},\ \bibinfo {pages} {421} (\bibinfo {year}
  {2017})}\BibitemShut {NoStop}%
\bibitem [{\citenamefont {Jansen}, \citenamefont {Liu},\ and\ \citenamefont
  {{\'A}ngy{\'a}n}(2010)}]{jansenEquivalenceRingcoupledCluster2010}%
  \BibitemOpen
  \bibfield  {author} {\bibinfo {author} {\bibfnamefont {G.}~\bibnamefont
  {Jansen}}, \bibinfo {author} {\bibfnamefont {R.-F.}\ \bibnamefont {Liu}}, \
  and\ \bibinfo {author} {\bibfnamefont {J.~G.}\ \bibnamefont
  {{\'A}ngy{\'a}n}},\ }\href {\doibase 10.1063/1.3481575} {\bibfield  {journal}
  {\bibinfo  {journal} {The Journal of Chemical Physics}\ }\textbf {\bibinfo
  {volume} {133}},\ \bibinfo {pages} {154106} (\bibinfo {year}
  {2010})}\BibitemShut {NoStop}%
\bibitem [{\citenamefont {{\'A}ngy{\'a}n}\ \emph {et~al.}(2011)\citenamefont
  {{\'A}ngy{\'a}n}, \citenamefont {Liu}, \citenamefont {Toulouse},\ and\
  \citenamefont {Jansen}}]{angyanCorrelationEnergyExpressions2011}%
  \BibitemOpen
  \bibfield  {author} {\bibinfo {author} {\bibfnamefont {J.~G.}\ \bibnamefont
  {{\'A}ngy{\'a}n}}, \bibinfo {author} {\bibfnamefont {R.-F.}\ \bibnamefont
  {Liu}}, \bibinfo {author} {\bibfnamefont {J.}~\bibnamefont {Toulouse}}, \
  and\ \bibinfo {author} {\bibfnamefont {G.}~\bibnamefont {Jansen}},\ }\href
  {\doibase 10.1021/ct200501r} {\bibfield  {journal} {\bibinfo  {journal}
  {Journal of Chemical Theory and Computation}\ }\textbf {\bibinfo {volume}
  {7}},\ \bibinfo {pages} {3116} (\bibinfo {year} {2011})}\BibitemShut
  {NoStop}%
\bibitem [{\citenamefont {Taube}\ and\ \citenamefont
  {Bartlett}(2008)}]{taubeFrozenNaturalOrbital2008}%
  \BibitemOpen
  \bibfield  {author} {\bibinfo {author} {\bibfnamefont {A.~G.}\ \bibnamefont
  {Taube}}\ and\ \bibinfo {author} {\bibfnamefont {R.~J.}\ \bibnamefont
  {Bartlett}},\ }\href {\doibase 10.1063/1.2902285} {\bibfield  {journal}
  {\bibinfo  {journal} {The Journal of Chemical Physics}\ }\textbf {\bibinfo
  {volume} {128}},\ \bibinfo {pages} {164101} (\bibinfo {year}
  {2008})}\BibitemShut {NoStop}%
\bibitem [{\citenamefont {Ramberger}\ \emph {et~al.}(2019)\citenamefont
  {Ramberger}, \citenamefont {Sukurma}, \citenamefont {Sch{\"a}fer},\ and\
  \citenamefont {Kresse}}]{rambergerRPANaturalOrbitals2019}%
  \BibitemOpen
  \bibfield  {author} {\bibinfo {author} {\bibfnamefont {B.}~\bibnamefont
  {Ramberger}}, \bibinfo {author} {\bibfnamefont {Z.}~\bibnamefont {Sukurma}},
  \bibinfo {author} {\bibfnamefont {T.}~\bibnamefont {Sch{\"a}fer}}, \ and\
  \bibinfo {author} {\bibfnamefont {G.}~\bibnamefont {Kresse}},\ }\href
  {\doibase 10.1063/1.5128415} {\bibfield  {journal} {\bibinfo  {journal} {The
  Journal of Chemical Physics}\ }\textbf {\bibinfo {volume} {151}},\ \bibinfo
  {pages} {214106} (\bibinfo {year} {2019})}\BibitemShut {NoStop}%
\bibitem [{\citenamefont {Shepherd}\ \emph {et~al.}(2012)\citenamefont
  {Shepherd}, \citenamefont {Gr{\"u}neis}, \citenamefont {Booth}, \citenamefont
  {Kresse},\ and\ \citenamefont
  {Alavi}}]{shepherdConvergenceManybodyWavefunction2012}%
  \BibitemOpen
  \bibfield  {author} {\bibinfo {author} {\bibfnamefont {J.~J.}\ \bibnamefont
  {Shepherd}}, \bibinfo {author} {\bibfnamefont {A.}~\bibnamefont
  {Gr{\"u}neis}}, \bibinfo {author} {\bibfnamefont {G.~H.}\ \bibnamefont
  {Booth}}, \bibinfo {author} {\bibfnamefont {G.}~\bibnamefont {Kresse}}, \
  and\ \bibinfo {author} {\bibfnamefont {A.}~\bibnamefont {Alavi}},\ }\href
  {\doibase 10.1103/PhysRevB.86.035111} {\bibfield  {journal} {\bibinfo
  {journal} {Physical Review B}\ }\textbf {\bibinfo {volume} {86}},\ \bibinfo
  {pages} {035111} (\bibinfo {year} {2012})}\BibitemShut {NoStop}%
\bibitem [{\citenamefont {Callahan}, \citenamefont {Lange},\ and\ \citenamefont
  {Berkelbach}(2021)}]{callahanDynamicalCorrelationEnergy2021}%
  \BibitemOpen
  \bibfield  {author} {\bibinfo {author} {\bibfnamefont {J.~M.}\ \bibnamefont
  {Callahan}}, \bibinfo {author} {\bibfnamefont {M.~F.}\ \bibnamefont {Lange}},
  \ and\ \bibinfo {author} {\bibfnamefont {T.~C.}\ \bibnamefont {Berkelbach}},\
  }\href {\doibase 10.1063/5.0049890} {\bibfield  {journal} {\bibinfo
  {journal} {The Journal of Chemical Physics}\ }\textbf {\bibinfo {volume}
  {154}},\ \bibinfo {pages} {211105} (\bibinfo {year} {2021})}\BibitemShut
  {NoStop}%
\bibitem [{\citenamefont {Neufeld}, \citenamefont {Ye},\ and\ \citenamefont
  {Berkelbach}(2022)}]{neufeldGroundStatePropertiesMetallic2022}%
  \BibitemOpen
  \bibfield  {author} {\bibinfo {author} {\bibfnamefont {V.~A.}\ \bibnamefont
  {Neufeld}}, \bibinfo {author} {\bibfnamefont {H.-Z.}\ \bibnamefont {Ye}}, \
  and\ \bibinfo {author} {\bibfnamefont {T.~C.}\ \bibnamefont {Berkelbach}},\
  }\href {\doibase 10.1021/acs.jpclett.2c01828} {\bibfield  {journal} {\bibinfo
   {journal} {The Journal of Physical Chemistry Letters}\ }\textbf {\bibinfo
  {volume} {13}},\ \bibinfo {pages} {7497} (\bibinfo {year}
  {2022})}\BibitemShut {NoStop}%
\bibitem [{\citenamefont {Mihm}, \citenamefont {Weiler},\ and\ \citenamefont
  {Shepherd}(2023)}]{mihmHowExchangeEnergy2023}%
  \BibitemOpen
  \bibfield  {author} {\bibinfo {author} {\bibfnamefont {T.~N.}\ \bibnamefont
  {Mihm}}, \bibinfo {author} {\bibfnamefont {L.}~\bibnamefont {Weiler}}, \ and\
  \bibinfo {author} {\bibfnamefont {J.~J.}\ \bibnamefont {Shepherd}},\ }\href
  {\doibase 10.1021/acs.jctc.2c00737} {\bibfield  {journal} {\bibinfo
  {journal} {Journal of Chemical Theory and Computation}\ }\textbf {\bibinfo
  {volume} {19}},\ \bibinfo {pages} {1686} (\bibinfo {year}
  {2023})}\BibitemShut {NoStop}%
\bibitem [{\citenamefont {Masios}\ \emph {et~al.}(2023)\citenamefont {Masios},
  \citenamefont {Irmler}, \citenamefont {Sch{\"a}fer},\ and\ \citenamefont
  {Gr{\"u}neis}}]{masiosAvertingInfraredCatastrophe2023}%
  \BibitemOpen
  \bibfield  {author} {\bibinfo {author} {\bibfnamefont {N.}~\bibnamefont
  {Masios}}, \bibinfo {author} {\bibfnamefont {A.}~\bibnamefont {Irmler}},
  \bibinfo {author} {\bibfnamefont {T.}~\bibnamefont {Sch{\"a}fer}}, \ and\
  \bibinfo {author} {\bibfnamefont {A.}~\bibnamefont {Gr{\"u}neis}},\ }\href
  {\doibase 10.1103/PhysRevLett.131.186401} {\bibfield  {journal} {\bibinfo
  {journal} {Physical Review Letters}\ }\textbf {\bibinfo {volume} {131}},\
  \bibinfo {pages} {186401} (\bibinfo {year} {2023})}\BibitemShut {NoStop}%
\bibitem [{\citenamefont {Neufeld}\ and\ \citenamefont
  {Berkelbach}(2023)}]{neufeldHighlyAccurateElectronic2023}%
  \BibitemOpen
  \bibfield  {author} {\bibinfo {author} {\bibfnamefont {V.~A.}\ \bibnamefont
  {Neufeld}}\ and\ \bibinfo {author} {\bibfnamefont {T.~C.}\ \bibnamefont
  {Berkelbach}},\ }\href@noop {} {\bibfield  {journal} {\bibinfo  {journal}
  {Physical Review Letters}\ }\textbf {\bibinfo {volume} {131}},\ \bibinfo
  {pages} {186402} (\bibinfo {year} {2023})}\BibitemShut {NoStop}%
\bibitem [{\citenamefont
  {He{\ss}elmann}(2012)}]{hesselmannRandomphaseapproximationCorrelationMethod2012a}%
  \BibitemOpen
  \bibfield  {author} {\bibinfo {author} {\bibfnamefont {A.}~\bibnamefont
  {He{\ss}elmann}},\ }\href {\doibase 10.1103/PhysRevA.85.012517} {\bibfield
  {journal} {\bibinfo  {journal} {Physical Review A}\ }\textbf {\bibinfo
  {volume} {85}},\ \bibinfo {pages} {012517} (\bibinfo {year}
  {2012})}\BibitemShut {NoStop}%
\bibitem [{\citenamefont
  {K{\'a}llay}(2015)}]{kallayLinearscalingImplementationDirect2015}%
  \BibitemOpen
  \bibfield  {author} {\bibinfo {author} {\bibfnamefont {M.}~\bibnamefont
  {K{\'a}llay}},\ }\href {\doibase 10.1063/1.4921542} {\bibfield  {journal}
  {\bibinfo  {journal} {The Journal of Chemical Physics}\ }\textbf {\bibinfo
  {volume} {142}},\ \bibinfo {pages} {204105} (\bibinfo {year}
  {2015})}\BibitemShut {NoStop}%
\bibitem [{\citenamefont {Perdew}, \citenamefont {Burke},\ and\ \citenamefont
  {Ernzerhof}(1996)}]{perdewGeneralizedGradientApproximation1996}%
  \BibitemOpen
  \bibfield  {author} {\bibinfo {author} {\bibfnamefont {J.~P.}\ \bibnamefont
  {Perdew}}, \bibinfo {author} {\bibfnamefont {K.}~\bibnamefont {Burke}}, \
  and\ \bibinfo {author} {\bibfnamefont {M.}~\bibnamefont {Ernzerhof}},\ }\href
  {\doibase 10.1103/PhysRevLett.77.3865} {\bibfield  {journal} {\bibinfo
  {journal} {Physical Review Letters}\ }\textbf {\bibinfo {volume} {77}},\
  \bibinfo {pages} {3865} (\bibinfo {year} {1996})}\BibitemShut {NoStop}%
\bibitem [{\citenamefont {Song}\ \emph {et~al.}(2026)\citenamefont {Song},
  \citenamefont {Gong}, \citenamefont {Bakry},\ and\ \citenamefont
  {Ye}}]{songRandomPhaseApproximationbased2026}%
  \BibitemOpen
  \bibfield  {author} {\bibinfo {author} {\bibfnamefont {R.}~\bibnamefont
  {Song}}, \bibinfo {author} {\bibfnamefont {X.}~\bibnamefont {Gong}}, \bibinfo
  {author} {\bibfnamefont {A.}~\bibnamefont {Bakry}}, \ and\ \bibinfo {author}
  {\bibfnamefont {H.-Z.}\ \bibnamefont {Ye}},\ }\href@noop {} {\bibfield
  {journal} {\bibinfo  {journal} {The Journal of Chemical Physics}\ }\textbf
  {\bibinfo {volume} {164}} (\bibinfo {year} {2026})}\BibitemShut {NoStop}%
\bibitem [{\citenamefont {Song}, \citenamefont {Gong},\ and\ \citenamefont
  {Ye}(2025)}]{songUnphysicalSolutionsCoupledclusterbased2025}%
  \BibitemOpen
  \bibfield  {author} {\bibinfo {author} {\bibfnamefont {R.}~\bibnamefont
  {Song}}, \bibinfo {author} {\bibfnamefont {X.}~\bibnamefont {Gong}}, \ and\
  \bibinfo {author} {\bibfnamefont {H.-Z.}\ \bibnamefont {Ye}},\ }\href
  {\doibase 10.1063/5.0297250} {\bibfield  {journal} {\bibinfo  {journal} {The
  Journal of Chemical Physics}\ }\textbf {\bibinfo {volume} {163}},\ \bibinfo
  {pages} {161103} (\bibinfo {year} {2025})}\BibitemShut {NoStop}%
\bibitem [{\citenamefont
  {Whitten}(1973)}]{whittenCoulombicPotentialEnergy1973}%
  \BibitemOpen
  \bibfield  {author} {\bibinfo {author} {\bibfnamefont {J.~L.}\ \bibnamefont
  {Whitten}},\ }\href {\doibase 10.1063/1.1679012} {\bibfield  {journal}
  {\bibinfo  {journal} {The Journal of Chemical Physics}\ }\textbf {\bibinfo
  {volume} {58}},\ \bibinfo {pages} {4496} (\bibinfo {year}
  {1973})}\BibitemShut {NoStop}%
\bibitem [{\citenamefont {Feyereisen}, \citenamefont {Fitzgerald},\ and\
  \citenamefont {Komornicki}(1993)}]{feyereisenUseApproximateIntegrals1993}%
  \BibitemOpen
  \bibfield  {author} {\bibinfo {author} {\bibfnamefont {M.}~\bibnamefont
  {Feyereisen}}, \bibinfo {author} {\bibfnamefont {G.}~\bibnamefont
  {Fitzgerald}}, \ and\ \bibinfo {author} {\bibfnamefont {A.}~\bibnamefont
  {Komornicki}},\ }\href {\doibase 10.1016/0009-2614(93)87156-W} {\bibfield
  {journal} {\bibinfo  {journal} {Chemical Physics Letters}\ }\textbf {\bibinfo
  {volume} {208}},\ \bibinfo {pages} {359} (\bibinfo {year}
  {1993})}\BibitemShut {NoStop}%
\bibitem [{\citenamefont {Sun}\ \emph {et~al.}(2017)\citenamefont {Sun},
  \citenamefont {Berkelbach}, \citenamefont {McClain},\ and\ \citenamefont
  {Chan}}]{sunGaussianPlanewaveMixed2017}%
  \BibitemOpen
  \bibfield  {author} {\bibinfo {author} {\bibfnamefont {Q.}~\bibnamefont
  {Sun}}, \bibinfo {author} {\bibfnamefont {T.~C.}\ \bibnamefont {Berkelbach}},
  \bibinfo {author} {\bibfnamefont {J.~D.}\ \bibnamefont {McClain}}, \ and\
  \bibinfo {author} {\bibfnamefont {G.~K.-L.}\ \bibnamefont {Chan}},\ }\href
  {\doibase 10.1063/1.4998644} {\bibfield  {journal} {\bibinfo  {journal} {The
  Journal of Chemical Physics}\ }\textbf {\bibinfo {volume} {147}},\ \bibinfo
  {pages} {164119} (\bibinfo {year} {2017})}\BibitemShut {NoStop}%
\bibitem [{\citenamefont {Ye}\ and\ \citenamefont
  {Berkelbach}(2021{\natexlab{a}})}]{yeFastPeriodicGaussian2021}%
  \BibitemOpen
  \bibfield  {author} {\bibinfo {author} {\bibfnamefont {H.-Z.}\ \bibnamefont
  {Ye}}\ and\ \bibinfo {author} {\bibfnamefont {T.~C.}\ \bibnamefont
  {Berkelbach}},\ }\href {\doibase 10.1063/5.0046617} {\bibfield  {journal}
  {\bibinfo  {journal} {The Journal of Chemical Physics}\ }\textbf {\bibinfo
  {volume} {154}},\ \bibinfo {pages} {131104} (\bibinfo {year}
  {2021}{\natexlab{a}})}\BibitemShut {NoStop}%
\bibitem [{\citenamefont {Koch}\ and\ \citenamefont {{S{\'a}nchez de
  Mer{\'a}s}}(2000)}]{kochSizeintensiveDecompositionOrbital2000}%
  \BibitemOpen
  \bibfield  {author} {\bibinfo {author} {\bibfnamefont {H.}~\bibnamefont
  {Koch}}\ and\ \bibinfo {author} {\bibfnamefont {A.}~\bibnamefont
  {{S{\'a}nchez de Mer{\'a}s}}},\ }\href {\doibase 10.1063/1.481910} {\bibfield
   {journal} {\bibinfo  {journal} {The Journal of Chemical Physics}\ }\textbf
  {\bibinfo {volume} {113}},\ \bibinfo {pages} {508} (\bibinfo {year}
  {2000})}\BibitemShut {NoStop}%
\bibitem [{\citenamefont {Beebe}\ and\ \citenamefont
  {Linderberg}(1977)}]{beebeSimplificationsGenerationTransformation1977}%
  \BibitemOpen
  \bibfield  {author} {\bibinfo {author} {\bibfnamefont {N.~H.~F.}\
  \bibnamefont {Beebe}}\ and\ \bibinfo {author} {\bibfnamefont
  {J.}~\bibnamefont {Linderberg}},\ }\href {\doibase 10.1002/qua.560120408}
  {\bibfield  {journal} {\bibinfo  {journal} {International Journal of Quantum
  Chemistry}\ }\textbf {\bibinfo {volume} {12}},\ \bibinfo {pages} {683}
  (\bibinfo {year} {1977})}\BibitemShut {NoStop}%
\bibitem [{\citenamefont {Aquilante}\ \emph {et~al.}(2011)\citenamefont
  {Aquilante}, \citenamefont {Boman}, \citenamefont {Bostr{\"o}m},
  \citenamefont {Koch}, \citenamefont {Lindh}, \citenamefont {De~Mer{\'a}s},\
  and\ \citenamefont
  {Pedersen}}]{aquilanteCholeskyDecompositionTechniques2011}%
  \BibitemOpen
  \bibfield  {author} {\bibinfo {author} {\bibfnamefont {F.}~\bibnamefont
  {Aquilante}}, \bibinfo {author} {\bibfnamefont {L.}~\bibnamefont {Boman}},
  \bibinfo {author} {\bibfnamefont {J.}~\bibnamefont {Bostr{\"o}m}}, \bibinfo
  {author} {\bibfnamefont {H.}~\bibnamefont {Koch}}, \bibinfo {author}
  {\bibfnamefont {R.}~\bibnamefont {Lindh}}, \bibinfo {author} {\bibfnamefont
  {A.~S.}\ \bibnamefont {De~Mer{\'a}s}}, \ and\ \bibinfo {author}
  {\bibfnamefont {T.~B.}\ \bibnamefont {Pedersen}},\ }in\ \href {\doibase
  10.1007/978-90-481-2853-2_13} {\emph {\bibinfo {booktitle} {Linear-{{Scaling
  Techniques}} in {{Computational Chemistry}} and {{Physics}}}}},\
  Vol.~\bibinfo {volume} {13},\ \bibinfo {editor} {edited by\ \bibinfo {editor}
  {\bibfnamefont {R.}~\bibnamefont {Zalesny}}, \bibinfo {editor} {\bibfnamefont
  {M.~G.}\ \bibnamefont {Papadopoulos}}, \bibinfo {editor} {\bibfnamefont
  {P.~G.}\ \bibnamefont {Mezey}}, \ and\ \bibinfo {editor} {\bibfnamefont
  {J.}~\bibnamefont {Leszczynski}}}\ (\bibinfo  {publisher} {Springer
  Netherlands},\ \bibinfo {address} {Dordrecht},\ \bibinfo {year} {2011})\ pp.\
  \bibinfo {pages} {301--343}\BibitemShut {NoStop}%
\bibitem [{\citenamefont {Paier}\ \emph {et~al.}(2010)\citenamefont {Paier},
  \citenamefont {Janesko}, \citenamefont {Henderson}, \citenamefont {Scuseria},
  \citenamefont {Gr{\"u}neis},\ and\ \citenamefont
  {Kresse}}]{paierHybridFunctionalsIncluding2010}%
  \BibitemOpen
  \bibfield  {author} {\bibinfo {author} {\bibfnamefont {J.}~\bibnamefont
  {Paier}}, \bibinfo {author} {\bibfnamefont {B.~G.}\ \bibnamefont {Janesko}},
  \bibinfo {author} {\bibfnamefont {T.~M.}\ \bibnamefont {Henderson}}, \bibinfo
  {author} {\bibfnamefont {G.~E.}\ \bibnamefont {Scuseria}}, \bibinfo {author}
  {\bibfnamefont {A.}~\bibnamefont {Gr{\"u}neis}}, \ and\ \bibinfo {author}
  {\bibfnamefont {G.}~\bibnamefont {Kresse}},\ }\href {\doibase
  10.1063/1.3317437} {\bibfield  {journal} {\bibinfo  {journal} {The Journal of
  Chemical Physics}\ }\textbf {\bibinfo {volume} {132}},\ \bibinfo {pages}
  {094103} (\bibinfo {year} {2010})}\BibitemShut {NoStop}%
\bibitem [{\citenamefont
  {Grimme}(2003)}]{grimmeImprovedSecondorderMollerPlesset2003}%
  \BibitemOpen
  \bibfield  {author} {\bibinfo {author} {\bibfnamefont {S.}~\bibnamefont
  {Grimme}},\ }\href {\doibase 10.1063/1.1569242} {\bibfield  {journal}
  {\bibinfo  {journal} {The Journal of Chemical Physics}\ }\textbf {\bibinfo
  {volume} {118}},\ \bibinfo {pages} {9095} (\bibinfo {year}
  {2003})}\BibitemShut {NoStop}%
\bibitem [{\citenamefont {Goldzak}\ \emph {et~al.}(2022)\citenamefont
  {Goldzak}, \citenamefont {Wang}, \citenamefont {Ye},\ and\ \citenamefont
  {Berkelbach}}]{goldzakAccurateThermochemistryCovalent2022}%
  \BibitemOpen
  \bibfield  {author} {\bibinfo {author} {\bibfnamefont {T.}~\bibnamefont
  {Goldzak}}, \bibinfo {author} {\bibfnamefont {X.}~\bibnamefont {Wang}},
  \bibinfo {author} {\bibfnamefont {H.-Z.}\ \bibnamefont {Ye}}, \ and\ \bibinfo
  {author} {\bibfnamefont {T.~C.}\ \bibnamefont {Berkelbach}},\ }\href
  {\doibase 10.1063/5.0119633} {\bibfield  {journal} {\bibinfo  {journal} {The
  Journal of Chemical Physics}\ }\textbf {\bibinfo {volume} {157}},\ \bibinfo
  {pages} {174112} (\bibinfo {year} {2022})}\BibitemShut {NoStop}%
\bibitem [{\citenamefont {Mezei}\ \emph {et~al.}(2017)\citenamefont {Mezei},
  \citenamefont {Csonka}, \citenamefont {Ruzsinszky},\ and\ \citenamefont
  {K{\'a}llay}}]{mezeiConstructionSpinComponentScaled2017}%
  \BibitemOpen
  \bibfield  {author} {\bibinfo {author} {\bibfnamefont {P.~D.}\ \bibnamefont
  {Mezei}}, \bibinfo {author} {\bibfnamefont {G.~I.}\ \bibnamefont {Csonka}},
  \bibinfo {author} {\bibfnamefont {A.}~\bibnamefont {Ruzsinszky}}, \ and\
  \bibinfo {author} {\bibfnamefont {M.}~\bibnamefont {K{\'a}llay}},\ }\href
  {\doibase 10.1021/acs.jctc.6b01140} {\bibfield  {journal} {\bibinfo
  {journal} {Journal of Chemical Theory and Computation}\ }\textbf {\bibinfo
  {volume} {13}},\ \bibinfo {pages} {796} (\bibinfo {year} {2017})}\BibitemShut
  {NoStop}%
\bibitem [{\citenamefont {Jung}\ \emph {et~al.}(2004)\citenamefont {Jung},
  \citenamefont {Lochan}, \citenamefont {Dutoi},\ and\ \citenamefont
  {Head-Gordon}}]{jungScaledOppositespinSecond2004}%
  \BibitemOpen
  \bibfield  {author} {\bibinfo {author} {\bibfnamefont {Y.}~\bibnamefont
  {Jung}}, \bibinfo {author} {\bibfnamefont {R.~C.}\ \bibnamefont {Lochan}},
  \bibinfo {author} {\bibfnamefont {A.~D.}\ \bibnamefont {Dutoi}}, \ and\
  \bibinfo {author} {\bibfnamefont {M.}~\bibnamefont {Head-Gordon}},\ }\href
  {\doibase 10.1063/1.1809602} {\bibfield  {journal} {\bibinfo  {journal} {The
  Journal of Chemical Physics}\ }\textbf {\bibinfo {volume} {121}},\ \bibinfo
  {pages} {9793} (\bibinfo {year} {2004})}\BibitemShut {NoStop}%
\bibitem [{\citenamefont {Rekkedal}\ \emph {et~al.}(2013)\citenamefont
  {Rekkedal}, \citenamefont {Coriani}, \citenamefont {Iozzi}, \citenamefont
  {Teale}, \citenamefont {Helgaker},\ and\ \citenamefont
  {Pedersen}}]{rekkedalCommunicationAnalyticGradients2013}%
  \BibitemOpen
  \bibfield  {author} {\bibinfo {author} {\bibfnamefont {J.}~\bibnamefont
  {Rekkedal}}, \bibinfo {author} {\bibfnamefont {S.}~\bibnamefont {Coriani}},
  \bibinfo {author} {\bibfnamefont {M.~F.}\ \bibnamefont {Iozzi}}, \bibinfo
  {author} {\bibfnamefont {A.~M.}\ \bibnamefont {Teale}}, \bibinfo {author}
  {\bibfnamefont {T.}~\bibnamefont {Helgaker}}, \ and\ \bibinfo {author}
  {\bibfnamefont {T.~B.}\ \bibnamefont {Pedersen}},\ }\href {\doibase
  10.1063/1.4819399} {\bibfield  {journal} {\bibinfo  {journal} {The Journal of
  Chemical Physics}\ }\textbf {\bibinfo {volume} {139}},\ \bibinfo {pages}
  {081101} (\bibinfo {year} {2013})}\BibitemShut {NoStop}%
\bibitem [{\citenamefont {Burow}\ \emph {et~al.}(2014)\citenamefont {Burow},
  \citenamefont {Bates}, \citenamefont {Furche},\ and\ \citenamefont
  {Eshuis}}]{burowAnalyticalFirstOrderMolecular2014}%
  \BibitemOpen
  \bibfield  {author} {\bibinfo {author} {\bibfnamefont {A.~M.}\ \bibnamefont
  {Burow}}, \bibinfo {author} {\bibfnamefont {J.~E.}\ \bibnamefont {Bates}},
  \bibinfo {author} {\bibfnamefont {F.}~\bibnamefont {Furche}}, \ and\ \bibinfo
  {author} {\bibfnamefont {H.}~\bibnamefont {Eshuis}},\ }\href {\doibase
  10.1021/ct4008553} {\bibfield  {journal} {\bibinfo  {journal} {Journal of
  Chemical Theory and Computation}\ }\textbf {\bibinfo {volume} {10}},\
  \bibinfo {pages} {180} (\bibinfo {year} {2014})}\BibitemShut {NoStop}%
\bibitem [{\citenamefont {Sun}\ \emph {et~al.}(2018)\citenamefont {Sun},
  \citenamefont {Berkelbach}, \citenamefont {Blunt}, \citenamefont {Booth},
  \citenamefont {Guo}, \citenamefont {Li}, \citenamefont {Liu}, \citenamefont
  {McClain}, \citenamefont {Sayfutyarova}, \citenamefont {Sharma},
  \citenamefont {Wouters},\ and\ \citenamefont
  {Chan}}]{sunPySCFPythonbasedSimulations2018}%
  \BibitemOpen
  \bibfield  {author} {\bibinfo {author} {\bibfnamefont {Q.}~\bibnamefont
  {Sun}}, \bibinfo {author} {\bibfnamefont {T.~C.}\ \bibnamefont {Berkelbach}},
  \bibinfo {author} {\bibfnamefont {N.~S.}\ \bibnamefont {Blunt}}, \bibinfo
  {author} {\bibfnamefont {G.~H.}\ \bibnamefont {Booth}}, \bibinfo {author}
  {\bibfnamefont {S.}~\bibnamefont {Guo}}, \bibinfo {author} {\bibfnamefont
  {Z.}~\bibnamefont {Li}}, \bibinfo {author} {\bibfnamefont {J.}~\bibnamefont
  {Liu}}, \bibinfo {author} {\bibfnamefont {J.~D.}\ \bibnamefont {McClain}},
  \bibinfo {author} {\bibfnamefont {E.~R.}\ \bibnamefont {Sayfutyarova}},
  \bibinfo {author} {\bibfnamefont {S.}~\bibnamefont {Sharma}}, \bibinfo
  {author} {\bibfnamefont {S.}~\bibnamefont {Wouters}}, \ and\ \bibinfo
  {author} {\bibfnamefont {G.~K.-L.}\ \bibnamefont {Chan}},\ }\href {\doibase
  10.1002/wcms.1340} {\bibfield  {journal} {\bibinfo  {journal} {WIREs
  Computational Molecular Science}\ }\textbf {\bibinfo {volume} {8}},\ \bibinfo
  {pages} {e1340} (\bibinfo {year} {2018})}\BibitemShut {NoStop}%
\bibitem [{\citenamefont {Sun}\ \emph {et~al.}(2020)\citenamefont {Sun},
  \citenamefont {Zhang}, \citenamefont {Banerjee}, \citenamefont {Bao},
  \citenamefont {Barbry}, \citenamefont {Blunt}, \citenamefont {Bogdanov},
  \citenamefont {Booth}, \citenamefont {Chen}, \citenamefont {Cui},
  \citenamefont {Eriksen}, \citenamefont {Gao}, \citenamefont {Guo},
  \citenamefont {Hermann}, \citenamefont {Hermes}, \citenamefont {Koh},
  \citenamefont {Koval}, \citenamefont {Lehtola}, \citenamefont {Li},
  \citenamefont {Liu}, \citenamefont {Mardirossian}, \citenamefont {McClain},
  \citenamefont {Motta}, \citenamefont {Mussard}, \citenamefont {Pham},
  \citenamefont {Pulkin}, \citenamefont {Purwanto}, \citenamefont {Robinson},
  \citenamefont {Ronca}, \citenamefont {Sayfutyarova}, \citenamefont
  {Scheurer}, \citenamefont {Schurkus}, \citenamefont {Smith}, \citenamefont
  {Sun}, \citenamefont {Sun}, \citenamefont {Upadhyay}, \citenamefont {Wagner},
  \citenamefont {Wang}, \citenamefont {White}, \citenamefont {Whitfield},
  \citenamefont {Williamson}, \citenamefont {Wouters}, \citenamefont {Yang},
  \citenamefont {Yu}, \citenamefont {Zhu}, \citenamefont {Berkelbach},
  \citenamefont {Sharma}, \citenamefont {Sokolov},\ and\ \citenamefont
  {Chan}}]{sunRecentDevelopmentsPySCF2020}%
  \BibitemOpen
  \bibfield  {author} {\bibinfo {author} {\bibfnamefont {Q.}~\bibnamefont
  {Sun}}, \bibinfo {author} {\bibfnamefont {X.}~\bibnamefont {Zhang}}, \bibinfo
  {author} {\bibfnamefont {S.}~\bibnamefont {Banerjee}}, \bibinfo {author}
  {\bibfnamefont {P.}~\bibnamefont {Bao}}, \bibinfo {author} {\bibfnamefont
  {M.}~\bibnamefont {Barbry}}, \bibinfo {author} {\bibfnamefont {N.~S.}\
  \bibnamefont {Blunt}}, \bibinfo {author} {\bibfnamefont {N.~A.}\ \bibnamefont
  {Bogdanov}}, \bibinfo {author} {\bibfnamefont {G.~H.}\ \bibnamefont {Booth}},
  \bibinfo {author} {\bibfnamefont {J.}~\bibnamefont {Chen}}, \bibinfo {author}
  {\bibfnamefont {Z.-H.}\ \bibnamefont {Cui}}, \bibinfo {author} {\bibfnamefont
  {J.~J.}\ \bibnamefont {Eriksen}}, \bibinfo {author} {\bibfnamefont
  {Y.}~\bibnamefont {Gao}}, \bibinfo {author} {\bibfnamefont {S.}~\bibnamefont
  {Guo}}, \bibinfo {author} {\bibfnamefont {J.}~\bibnamefont {Hermann}},
  \bibinfo {author} {\bibfnamefont {M.~R.}\ \bibnamefont {Hermes}}, \bibinfo
  {author} {\bibfnamefont {K.}~\bibnamefont {Koh}}, \bibinfo {author}
  {\bibfnamefont {P.}~\bibnamefont {Koval}}, \bibinfo {author} {\bibfnamefont
  {S.}~\bibnamefont {Lehtola}}, \bibinfo {author} {\bibfnamefont
  {Z.}~\bibnamefont {Li}}, \bibinfo {author} {\bibfnamefont {J.}~\bibnamefont
  {Liu}}, \bibinfo {author} {\bibfnamefont {N.}~\bibnamefont {Mardirossian}},
  \bibinfo {author} {\bibfnamefont {J.~D.}\ \bibnamefont {McClain}}, \bibinfo
  {author} {\bibfnamefont {M.}~\bibnamefont {Motta}}, \bibinfo {author}
  {\bibfnamefont {B.}~\bibnamefont {Mussard}}, \bibinfo {author} {\bibfnamefont
  {H.~Q.}\ \bibnamefont {Pham}}, \bibinfo {author} {\bibfnamefont
  {A.}~\bibnamefont {Pulkin}}, \bibinfo {author} {\bibfnamefont
  {W.}~\bibnamefont {Purwanto}}, \bibinfo {author} {\bibfnamefont {P.~J.}\
  \bibnamefont {Robinson}}, \bibinfo {author} {\bibfnamefont {E.}~\bibnamefont
  {Ronca}}, \bibinfo {author} {\bibfnamefont {E.~R.}\ \bibnamefont
  {Sayfutyarova}}, \bibinfo {author} {\bibfnamefont {M.}~\bibnamefont
  {Scheurer}}, \bibinfo {author} {\bibfnamefont {H.~F.}\ \bibnamefont
  {Schurkus}}, \bibinfo {author} {\bibfnamefont {J.~E.~T.}\ \bibnamefont
  {Smith}}, \bibinfo {author} {\bibfnamefont {C.}~\bibnamefont {Sun}}, \bibinfo
  {author} {\bibfnamefont {S.-N.}\ \bibnamefont {Sun}}, \bibinfo {author}
  {\bibfnamefont {S.}~\bibnamefont {Upadhyay}}, \bibinfo {author}
  {\bibfnamefont {L.~K.}\ \bibnamefont {Wagner}}, \bibinfo {author}
  {\bibfnamefont {X.}~\bibnamefont {Wang}}, \bibinfo {author} {\bibfnamefont
  {A.}~\bibnamefont {White}}, \bibinfo {author} {\bibfnamefont {J.~D.}\
  \bibnamefont {Whitfield}}, \bibinfo {author} {\bibfnamefont {M.~J.}\
  \bibnamefont {Williamson}}, \bibinfo {author} {\bibfnamefont
  {S.}~\bibnamefont {Wouters}}, \bibinfo {author} {\bibfnamefont
  {J.}~\bibnamefont {Yang}}, \bibinfo {author} {\bibfnamefont {J.~M.}\
  \bibnamefont {Yu}}, \bibinfo {author} {\bibfnamefont {T.}~\bibnamefont
  {Zhu}}, \bibinfo {author} {\bibfnamefont {T.~C.}\ \bibnamefont {Berkelbach}},
  \bibinfo {author} {\bibfnamefont {S.}~\bibnamefont {Sharma}}, \bibinfo
  {author} {\bibfnamefont {A.~Y.}\ \bibnamefont {Sokolov}}, \ and\ \bibinfo
  {author} {\bibfnamefont {G.~K.-L.}\ \bibnamefont {Chan}},\ }\href {\doibase
  10.1063/5.0006074} {\bibfield  {journal} {\bibinfo  {journal} {The Journal of
  Chemical Physics}\ }\textbf {\bibinfo {volume} {153}},\ \bibinfo {pages}
  {024109} (\bibinfo {year} {2020})}\BibitemShut {NoStop}%
\bibitem [{\citenamefont {Sun}\ \emph {et~al.}(2026)\citenamefont {Sun},
  \citenamefont {Hermes}, \citenamefont {Wu}, \citenamefont {Zhai},
  \citenamefont {Zhang}, \citenamefont {Ahmed}, \citenamefont {Aucar},
  \citenamefont {Backhouse}, \citenamefont {Banerjee}, \citenamefont {Bao},
  \citenamefont {Bogdanov}, \citenamefont {Bystrom}, \citenamefont {Chapoton},
  \citenamefont {Chen}, \citenamefont {Chernyshov}, \citenamefont {Clifford},
  \citenamefont {Cohen-Janes}, \citenamefont {Cui}, \citenamefont {Damour},
  \citenamefont {Dattani}, \citenamefont {Dittmer}, \citenamefont {Ehlert},
  \citenamefont {Eriksen}, \citenamefont {Evangelista}, \citenamefont {Ewing},
  \citenamefont {Farahvash}, \citenamefont {Focke}, \citenamefont {Gao},
  \citenamefont {Gasperich}, \citenamefont {Gillispie}, \citenamefont
  {Greiner}, \citenamefont {Hennefarth}, \citenamefont {Hermann}, \citenamefont
  {Hillenbrand}, \citenamefont {Huhtasalo}, \citenamefont {Ibrahim},
  \citenamefont {Jangid}, \citenamefont {Javaremi}, \citenamefont {Jenkins},
  \citenamefont {Jin}, \citenamefont {King}, \citenamefont {Kooi},
  \citenamefont {Kurian}, \citenamefont {Larsson}, \citenamefont {Lau},
  \citenamefont {Lee}, \citenamefont {Lehtola}, \citenamefont {Li},
  \citenamefont {Li}, \citenamefont {Li}, \citenamefont {Li}, \citenamefont
  {Li}, \citenamefont {Lykhin}, \citenamefont {Mahajan}, \citenamefont
  {Mauger}, \citenamefont {Mazo-Sevillano}, \citenamefont {Moussa},
  \citenamefont {Nakano}, \citenamefont {Neufeld}, \citenamefont {Peng},
  \citenamefont {Pham}, \citenamefont {Pinski}, \citenamefont {Pokhilko},
  \citenamefont {Pu}, \citenamefont {Qian}, \citenamefont {Quiton},
  \citenamefont {Schulze}, \citenamefont {Scott}, \citenamefont {Seal},
  \citenamefont {Serna}, \citenamefont {Smith}, \citenamefont {Smyser},
  \citenamefont {Stahl}, \citenamefont {Sun}, \citenamefont {Sung},
  \citenamefont {Trushin}, \citenamefont {Upadhyay}, \citenamefont {Vo},
  \citenamefont {Vogels}, \citenamefont {Wang}, \citenamefont {Wang},
  \citenamefont {Wang}, \citenamefont {Wang}, \citenamefont {Wang},
  \citenamefont {Williamson}, \citenamefont {Yang}, \citenamefont {Ye},
  \citenamefont {Yeh}, \citenamefont {Yu}, \citenamefont {Yu}, \citenamefont
  {Yu}, \citenamefont {Zhang}, \citenamefont {Zhang}, \citenamefont {Zhang},
  \citenamefont {Zhao}, \citenamefont {Zhou}, \citenamefont {Zhu},
  \citenamefont {Zhu}, \citenamefont {Berkelbach}, \citenamefont {Gagliardi},
  \citenamefont {Sharma}, \citenamefont {Sokolov},\ and\ \citenamefont
  {Kin-Lic~Chan}}]{sunPythonSimulationsChemistry2026}%
  \BibitemOpen
  \bibfield  {author} {\bibinfo {author} {\bibfnamefont {Q.}~\bibnamefont
  {Sun}}, \bibinfo {author} {\bibfnamefont {M.~R.}\ \bibnamefont {Hermes}},
  \bibinfo {author} {\bibfnamefont {X.}~\bibnamefont {Wu}}, \bibinfo {author}
  {\bibfnamefont {H.}~\bibnamefont {Zhai}}, \bibinfo {author} {\bibfnamefont
  {X.}~\bibnamefont {Zhang}}, \bibinfo {author} {\bibfnamefont {A.~M.}\
  \bibnamefont {Ahmed}}, \bibinfo {author} {\bibfnamefont {J.~J.}\ \bibnamefont
  {Aucar}}, \bibinfo {author} {\bibfnamefont {O.~J.}\ \bibnamefont
  {Backhouse}}, \bibinfo {author} {\bibfnamefont {S.}~\bibnamefont {Banerjee}},
  \bibinfo {author} {\bibfnamefont {P.}~\bibnamefont {Bao}}, \bibinfo {author}
  {\bibfnamefont {N.~A.}\ \bibnamefont {Bogdanov}}, \bibinfo {author}
  {\bibfnamefont {K.}~\bibnamefont {Bystrom}}, \bibinfo {author} {\bibfnamefont
  {F.}~\bibnamefont {Chapoton}}, \bibinfo {author} {\bibfnamefont {N.-Y.}\
  \bibnamefont {Chen}}, \bibinfo {author} {\bibfnamefont {I.~Y.}\ \bibnamefont
  {Chernyshov}}, \bibinfo {author} {\bibfnamefont {H.~S.}\ \bibnamefont
  {Clifford}}, \bibinfo {author} {\bibfnamefont {S.}~\bibnamefont
  {Cohen-Janes}}, \bibinfo {author} {\bibfnamefont {Z.-H.}\ \bibnamefont
  {Cui}}, \bibinfo {author} {\bibfnamefont {Y.~D.}\ \bibnamefont {Damour}},
  \bibinfo {author} {\bibfnamefont {N.}~\bibnamefont {Dattani}}, \bibinfo
  {author} {\bibfnamefont {L.~B.}\ \bibnamefont {Dittmer}}, \bibinfo {author}
  {\bibfnamefont {S.}~\bibnamefont {Ehlert}}, \bibinfo {author} {\bibfnamefont
  {J.~J.}\ \bibnamefont {Eriksen}}, \bibinfo {author} {\bibfnamefont {F.~A.}\
  \bibnamefont {Evangelista}}, \bibinfo {author} {\bibfnamefont {S.~A.}\
  \bibnamefont {Ewing}}, \bibinfo {author} {\bibfnamefont {A.}~\bibnamefont
  {Farahvash}}, \bibinfo {author} {\bibfnamefont {K.}~\bibnamefont {Focke}},
  \bibinfo {author} {\bibfnamefont {Y.}~\bibnamefont {Gao}}, \bibinfo {author}
  {\bibfnamefont {K.~E.}\ \bibnamefont {Gasperich}}, \bibinfo {author}
  {\bibfnamefont {N.}~\bibnamefont {Gillispie}}, \bibinfo {author}
  {\bibfnamefont {J.}~\bibnamefont {Greiner}}, \bibinfo {author} {\bibfnamefont
  {M.~R.}\ \bibnamefont {Hennefarth}}, \bibinfo {author} {\bibfnamefont
  {J.}~\bibnamefont {Hermann}}, \bibinfo {author} {\bibfnamefont
  {C.}~\bibnamefont {Hillenbrand}}, \bibinfo {author} {\bibfnamefont
  {J.}~\bibnamefont {Huhtasalo}}, \bibinfo {author} {\bibfnamefont
  {B.}~\bibnamefont {Ibrahim}}, \bibinfo {author} {\bibfnamefont
  {B.}~\bibnamefont {Jangid}}, \bibinfo {author} {\bibfnamefont {A.~N.}\
  \bibnamefont {Javaremi}}, \bibinfo {author} {\bibfnamefont {A.~J.}\
  \bibnamefont {Jenkins}}, \bibinfo {author} {\bibfnamefont {Y.}~\bibnamefont
  {Jin}}, \bibinfo {author} {\bibfnamefont {D.~S.}\ \bibnamefont {King}},
  \bibinfo {author} {\bibfnamefont {D.~P.}\ \bibnamefont {Kooi}}, \bibinfo
  {author} {\bibfnamefont {J.~S.}\ \bibnamefont {Kurian}}, \bibinfo {author}
  {\bibfnamefont {H.~R.}\ \bibnamefont {Larsson}}, \bibinfo {author}
  {\bibfnamefont {B.~T.~G.}\ \bibnamefont {Lau}}, \bibinfo {author}
  {\bibfnamefont {S.}~\bibnamefont {Lee}}, \bibinfo {author} {\bibfnamefont
  {S.}~\bibnamefont {Lehtola}}, \bibinfo {author} {\bibfnamefont
  {C.}~\bibnamefont {Li}}, \bibinfo {author} {\bibfnamefont {H.}~\bibnamefont
  {Li}}, \bibinfo {author} {\bibfnamefont {J.}~\bibnamefont {Li}}, \bibinfo
  {author} {\bibfnamefont {R.}~\bibnamefont {Li}}, \bibinfo {author}
  {\bibfnamefont {S.}~\bibnamefont {Li}}, \bibinfo {author} {\bibfnamefont
  {A.~O.}\ \bibnamefont {Lykhin}}, \bibinfo {author} {\bibfnamefont
  {A.}~\bibnamefont {Mahajan}}, \bibinfo {author} {\bibfnamefont
  {N.}~\bibnamefont {Mauger}}, \bibinfo {author} {\bibfnamefont {P.~d.}\
  \bibnamefont {Mazo-Sevillano}}, \bibinfo {author} {\bibfnamefont
  {J.}~\bibnamefont {Moussa}}, \bibinfo {author} {\bibfnamefont
  {K.}~\bibnamefont {Nakano}}, \bibinfo {author} {\bibfnamefont {V.~A.}\
  \bibnamefont {Neufeld}}, \bibinfo {author} {\bibfnamefont {L.}~\bibnamefont
  {Peng}}, \bibinfo {author} {\bibfnamefont {H.~Q.}\ \bibnamefont {Pham}},
  \bibinfo {author} {\bibfnamefont {P.}~\bibnamefont {Pinski}}, \bibinfo
  {author} {\bibfnamefont {P.}~\bibnamefont {Pokhilko}}, \bibinfo {author}
  {\bibfnamefont {Z.}~\bibnamefont {Pu}}, \bibinfo {author} {\bibfnamefont
  {Y.}~\bibnamefont {Qian}}, \bibinfo {author} {\bibfnamefont {S.~J.}\
  \bibnamefont {Quiton}}, \bibinfo {author} {\bibfnamefont {W.~T.}\
  \bibnamefont {Schulze}}, \bibinfo {author} {\bibfnamefont {T.~R.}\
  \bibnamefont {Scott}}, \bibinfo {author} {\bibfnamefont {A.}~\bibnamefont
  {Seal}}, \bibinfo {author} {\bibfnamefont {J.~D.}\ \bibnamefont {Serna}},
  \bibinfo {author} {\bibfnamefont {J.~E.~T.}\ \bibnamefont {Smith}}, \bibinfo
  {author} {\bibfnamefont {K.~E.}\ \bibnamefont {Smyser}}, \bibinfo {author}
  {\bibfnamefont {T.}~\bibnamefont {Stahl}}, \bibinfo {author} {\bibfnamefont
  {C.}~\bibnamefont {Sun}}, \bibinfo {author} {\bibfnamefont {K.~J.}\
  \bibnamefont {Sung}}, \bibinfo {author} {\bibfnamefont {E.}~\bibnamefont
  {Trushin}}, \bibinfo {author} {\bibfnamefont {S.}~\bibnamefont {Upadhyay}},
  \bibinfo {author} {\bibfnamefont {E.~A.}\ \bibnamefont {Vo}}, \bibinfo
  {author} {\bibfnamefont {T.}~\bibnamefont {Vogels}}, \bibinfo {author}
  {\bibfnamefont {S.}~\bibnamefont {Wang}}, \bibinfo {author} {\bibfnamefont
  {T.}~\bibnamefont {Wang}}, \bibinfo {author} {\bibfnamefont {X.}~\bibnamefont
  {Wang}}, \bibinfo {author} {\bibfnamefont {X.}~\bibnamefont {Wang}}, \bibinfo
  {author} {\bibfnamefont {Y.}~\bibnamefont {Wang}}, \bibinfo {author}
  {\bibfnamefont {M.}~\bibnamefont {Williamson}}, \bibinfo {author}
  {\bibfnamefont {J.}~\bibnamefont {Yang}}, \bibinfo {author} {\bibfnamefont
  {H.-Z.}\ \bibnamefont {Ye}}, \bibinfo {author} {\bibfnamefont {C.-N.}\
  \bibnamefont {Yeh}}, \bibinfo {author} {\bibfnamefont {H.}~\bibnamefont
  {Yu}}, \bibinfo {author} {\bibfnamefont {J.}~\bibnamefont {Yu}}, \bibinfo
  {author} {\bibfnamefont {V.~W.-z.}\ \bibnamefont {Yu}}, \bibinfo {author}
  {\bibfnamefont {C.}~\bibnamefont {Zhang}}, \bibinfo {author} {\bibfnamefont
  {D.}~\bibnamefont {Zhang}}, \bibinfo {author} {\bibfnamefont
  {Y.}~\bibnamefont {Zhang}}, \bibinfo {author} {\bibfnamefont
  {Z.}~\bibnamefont {Zhao}}, \bibinfo {author} {\bibfnamefont {Z.}~\bibnamefont
  {Zhou}}, \bibinfo {author} {\bibfnamefont {A.~J.}\ \bibnamefont {Zhu}},
  \bibinfo {author} {\bibfnamefont {T.}~\bibnamefont {Zhu}}, \bibinfo {author}
  {\bibfnamefont {T.~C.}\ \bibnamefont {Berkelbach}}, \bibinfo {author}
  {\bibfnamefont {L.}~\bibnamefont {Gagliardi}}, \bibinfo {author}
  {\bibfnamefont {S.}~\bibnamefont {Sharma}}, \bibinfo {author} {\bibfnamefont
  {A.~Y.}\ \bibnamefont {Sokolov}}, \ and\ \bibinfo {author} {\bibfnamefont
  {G.}~\bibnamefont {Kin-Lic~Chan}},\ }\href {\doibase 10.1063/5.0337441}
  {\bibfield  {journal} {\bibinfo  {journal} {The Journal of Chemical Physics}\
  }\textbf {\bibinfo {volume} {165}},\ \bibinfo {pages} {102502} (\bibinfo
  {year} {2026})}\BibitemShut {NoStop}%
\bibitem [{\citenamefont {Sun}(2015)}]{sunLibcintEfficientGeneral2015}%
  \BibitemOpen
  \bibfield  {author} {\bibinfo {author} {\bibfnamefont {Q.}~\bibnamefont
  {Sun}},\ }\href {\doibase 10.1002/jcc.23981} {\bibfield  {journal} {\bibinfo
  {journal} {Journal of Computational Chemistry}\ }\textbf {\bibinfo {volume}
  {36}},\ \bibinfo {pages} {1664} (\bibinfo {year} {2015})}\BibitemShut
  {NoStop}%
\bibitem [{\citenamefont {Ye}\ and\ \citenamefont
  {Berkelbach}(2022)}]{yeCorrelationConsistentGaussianBasis2022}%
  \BibitemOpen
  \bibfield  {author} {\bibinfo {author} {\bibfnamefont {H.-Z.}\ \bibnamefont
  {Ye}}\ and\ \bibinfo {author} {\bibfnamefont {T.~C.}\ \bibnamefont
  {Berkelbach}},\ }\href {\doibase 10.1021/acs.jctc.1c01245} {\bibfield
  {journal} {\bibinfo  {journal} {Journal of Chemical Theory and Computation}\
  }\textbf {\bibinfo {volume} {18}},\ \bibinfo {pages} {1595} (\bibinfo {year}
  {2022})}\BibitemShut {NoStop}%
\bibitem [{\citenamefont {Goedecker}, \citenamefont {Teter},\ and\
  \citenamefont {Hutter}(1996)}]{goedeckerSeparableDualspaceGaussian1996}%
  \BibitemOpen
  \bibfield  {author} {\bibinfo {author} {\bibfnamefont {S.}~\bibnamefont
  {Goedecker}}, \bibinfo {author} {\bibfnamefont {M.}~\bibnamefont {Teter}}, \
  and\ \bibinfo {author} {\bibfnamefont {J.}~\bibnamefont {Hutter}},\ }\href
  {\doibase 10.1103/PhysRevB.54.1703} {\bibfield  {journal} {\bibinfo
  {journal} {Physical Review B}\ }\textbf {\bibinfo {volume} {54}},\ \bibinfo
  {pages} {1703} (\bibinfo {year} {1996})}\BibitemShut {NoStop}%
\bibitem [{\citenamefont {Hartwigsen}, \citenamefont {Goedecker},\ and\
  \citenamefont {Hutter}(1998)}]{hartwigsenRelativisticSeparableDualspace1998}%
  \BibitemOpen
  \bibfield  {author} {\bibinfo {author} {\bibfnamefont {C.}~\bibnamefont
  {Hartwigsen}}, \bibinfo {author} {\bibfnamefont {S.}~\bibnamefont
  {Goedecker}}, \ and\ \bibinfo {author} {\bibfnamefont {J.}~\bibnamefont
  {Hutter}},\ }\href {\doibase 10.1103/PhysRevB.58.3641} {\bibfield  {journal}
  {\bibinfo  {journal} {Physical Review B}\ }\textbf {\bibinfo {volume} {58}},\
  \bibinfo {pages} {3641} (\bibinfo {year} {1998})}\BibitemShut {NoStop}%
\bibitem [{\citenamefont {Hutter}(2019)}]{hutterGTHPseudopotentials2019}%
  \BibitemOpen
  \bibfield  {author} {\bibinfo {author} {\bibfnamefont {J.}~\bibnamefont
  {Hutter}},\ }\href@noop {} {\enquote {\bibinfo {title} {New optimization of
  {{GTH}} pseudopotentials for {{PBE}}, {{SCAN}}, {{PBE0}} functionals. {{GTH}}
  pseudopotentials for {{Hartree--Fock}}. {{NLCC}} pseudopotentials for
  {{PBE}}},}\ }\bibinfo {howpublished}
  {\url{https://github.com/juerghutter/GTH}} (\bibinfo {year}
  {2019})\BibitemShut {NoStop}%
\bibitem [{\citenamefont {Dunning}(1989)}]{dunningGaussianBasisSets1989}%
  \BibitemOpen
  \bibfield  {author} {\bibinfo {author} {\bibfnamefont {J.}~\bibnamefont
  {Dunning}, \bibfnamefont {Thom~H.}},\ }\href {\doibase 10.1063/1.456153}
  {\bibfield  {journal} {\bibinfo  {journal} {The Journal of Chemical Physics}\
  }\textbf {\bibinfo {volume} {90}},\ \bibinfo {pages} {1007} (\bibinfo {year}
  {1989})}\BibitemShut {NoStop}%
\bibitem [{\citenamefont
  {Varandas}(2019)}]{varandasCBSExtrapolationHartree2019}%
  \BibitemOpen
  \bibfield  {author} {\bibinfo {author} {\bibfnamefont {A.~J.~C.}\
  \bibnamefont {Varandas}},\ }\href {\doibase 10.1039/C8CP07847E} {\bibfield
  {journal} {\bibinfo  {journal} {Physical Chemistry Chemical Physics}\
  }\textbf {\bibinfo {volume} {21}},\ \bibinfo {pages} {8022} (\bibinfo {year}
  {2019})}\BibitemShut {NoStop}%
\bibitem [{\citenamefont {Helgaker}\ \emph {et~al.}(1997)\citenamefont
  {Helgaker}, \citenamefont {Klopper}, \citenamefont {Koch},\ and\
  \citenamefont {Noga}}]{helgakerBasissetConvergenceCorrelated1997}%
  \BibitemOpen
  \bibfield  {author} {\bibinfo {author} {\bibfnamefont {T.}~\bibnamefont
  {Helgaker}}, \bibinfo {author} {\bibfnamefont {W.}~\bibnamefont {Klopper}},
  \bibinfo {author} {\bibfnamefont {H.}~\bibnamefont {Koch}}, \ and\ \bibinfo
  {author} {\bibfnamefont {J.}~\bibnamefont {Noga}},\ }\href {\doibase
  10.1063/1.473863} {\bibfield  {journal} {\bibinfo  {journal} {The Journal of
  Chemical Physics}\ }\textbf {\bibinfo {volume} {106}},\ \bibinfo {pages}
  {9639} (\bibinfo {year} {1997})}\BibitemShut {NoStop}%
\bibitem [{\citenamefont {Halkier}\ \emph {et~al.}(1998)\citenamefont
  {Halkier}, \citenamefont {Helgaker}, \citenamefont {J{\o}rgensen},
  \citenamefont {Klopper}, \citenamefont {Koch}, \citenamefont {Olsen},\ and\
  \citenamefont {Wilson}}]{halkierBasissetConvergenceCorrelated1998}%
  \BibitemOpen
  \bibfield  {author} {\bibinfo {author} {\bibfnamefont {A.}~\bibnamefont
  {Halkier}}, \bibinfo {author} {\bibfnamefont {T.}~\bibnamefont {Helgaker}},
  \bibinfo {author} {\bibfnamefont {P.}~\bibnamefont {J{\o}rgensen}}, \bibinfo
  {author} {\bibfnamefont {W.}~\bibnamefont {Klopper}}, \bibinfo {author}
  {\bibfnamefont {H.}~\bibnamefont {Koch}}, \bibinfo {author} {\bibfnamefont
  {J.}~\bibnamefont {Olsen}}, \ and\ \bibinfo {author} {\bibfnamefont {A.~K.}\
  \bibnamefont {Wilson}},\ }\href {\doibase 10.1016/S0009-2614(98)00111-0}
  {\bibfield  {journal} {\bibinfo  {journal} {Chemical Physics Letters}\
  }\textbf {\bibinfo {volume} {286}},\ \bibinfo {pages} {243} (\bibinfo {year}
  {1998})}\BibitemShut {NoStop}%
\bibitem [{\citenamefont {Ye}\ and\ \citenamefont
  {Berkelbach}(2021{\natexlab{b}})}]{yeTightDistancedependentEstimators2021}%
  \BibitemOpen
  \bibfield  {author} {\bibinfo {author} {\bibfnamefont {H.-Z.}\ \bibnamefont
  {Ye}}\ and\ \bibinfo {author} {\bibfnamefont {T.~C.}\ \bibnamefont
  {Berkelbach}},\ }\href {\doibase 10.1063/5.0064151} {\bibfield  {journal}
  {\bibinfo  {journal} {The Journal of Chemical Physics}\ }\textbf {\bibinfo
  {volume} {155}},\ \bibinfo {pages} {124106} (\bibinfo {year}
  {2021}{\natexlab{b}})}\BibitemShut {NoStop}%
\bibitem [{\citenamefont {Zhu}\ and\ \citenamefont
  {Chan}(2021)}]{zhuAllElectronGaussianBasedG0W02021}%
  \BibitemOpen
  \bibfield  {author} {\bibinfo {author} {\bibfnamefont {T.}~\bibnamefont
  {Zhu}}\ and\ \bibinfo {author} {\bibfnamefont {G.~K.-L.}\ \bibnamefont
  {Chan}},\ }\href {\doibase 10.1021/acs.jctc.0c00704} {\bibfield  {journal}
  {\bibinfo  {journal} {Journal of Chemical Theory and Computation}\ }\textbf
  {\bibinfo {volume} {17}},\ \bibinfo {pages} {727} (\bibinfo {year}
  {2021})}\BibitemShut {NoStop}%
\bibitem [{\citenamefont {Paier}\ \emph {et~al.}(2006)\citenamefont {Paier},
  \citenamefont {Marsman}, \citenamefont {Hummer}, \citenamefont {Kresse},
  \citenamefont {Gerber},\ and\ \citenamefont
  {{\'A}ngy{\'a}n}}]{paierScreenedHybridDensity2006}%
  \BibitemOpen
  \bibfield  {author} {\bibinfo {author} {\bibfnamefont {J.}~\bibnamefont
  {Paier}}, \bibinfo {author} {\bibfnamefont {M.}~\bibnamefont {Marsman}},
  \bibinfo {author} {\bibfnamefont {K.}~\bibnamefont {Hummer}}, \bibinfo
  {author} {\bibfnamefont {G.}~\bibnamefont {Kresse}}, \bibinfo {author}
  {\bibfnamefont {I.~C.}\ \bibnamefont {Gerber}}, \ and\ \bibinfo {author}
  {\bibfnamefont {J.~G.}\ \bibnamefont {{\'A}ngy{\'a}n}},\ }\href {\doibase
  10.1063/1.2187006} {\bibfield  {journal} {\bibinfo  {journal} {The Journal of
  Chemical Physics}\ }\textbf {\bibinfo {volume} {124}},\ \bibinfo {pages}
  {154709} (\bibinfo {year} {2006})}\BibitemShut {NoStop}%
\bibitem [{\citenamefont {Broqvist}, \citenamefont {Alkauskas},\ and\
  \citenamefont
  {Pasquarello}(2009)}]{broqvistHybridfunctionalCalculationsPlanewave2009}%
  \BibitemOpen
  \bibfield  {author} {\bibinfo {author} {\bibfnamefont {P.}~\bibnamefont
  {Broqvist}}, \bibinfo {author} {\bibfnamefont {A.}~\bibnamefont {Alkauskas}},
  \ and\ \bibinfo {author} {\bibfnamefont {A.}~\bibnamefont {Pasquarello}},\
  }\href {\doibase 10.1103/PhysRevB.80.085114} {\bibfield  {journal} {\bibinfo
  {journal} {Physical Review B}\ }\textbf {\bibinfo {volume} {80}},\ \bibinfo
  {pages} {085114} (\bibinfo {year} {2009})}\BibitemShut {NoStop}%
\bibitem [{\citenamefont {Sundararaman}\ and\ \citenamefont
  {Arias}(2013)}]{sundararamanRegularizationCoulombSingularity2013}%
  \BibitemOpen
  \bibfield  {author} {\bibinfo {author} {\bibfnamefont {R.}~\bibnamefont
  {Sundararaman}}\ and\ \bibinfo {author} {\bibfnamefont {T.~A.}\ \bibnamefont
  {Arias}},\ }\href {\doibase 10.1103/PhysRevB.87.165122} {\bibfield  {journal}
  {\bibinfo  {journal} {Physical Review B}\ }\textbf {\bibinfo {volume} {87}},\
  \bibinfo {pages} {165122} (\bibinfo {year} {2013})}\BibitemShut {NoStop}%
\bibitem [{\citenamefont {Gr{\"u}neis}, \citenamefont {Marsman},\ and\
  \citenamefont {Kresse}(2010)}]{gruneisSecondorderMollerPlesset2010}%
  \BibitemOpen
  \bibfield  {author} {\bibinfo {author} {\bibfnamefont {A.}~\bibnamefont
  {Gr{\"u}neis}}, \bibinfo {author} {\bibfnamefont {M.}~\bibnamefont
  {Marsman}}, \ and\ \bibinfo {author} {\bibfnamefont {G.}~\bibnamefont
  {Kresse}},\ }\href {\doibase 10.1063/1.3466765} {\bibfield  {journal}
  {\bibinfo  {journal} {The Journal of Chemical Physics}\ }\textbf {\bibinfo
  {volume} {133}},\ \bibinfo {pages} {074107} (\bibinfo {year}
  {2010})}\BibitemShut {NoStop}%
\bibitem [{\citenamefont
  {Baldereschi}(1973)}]{baldereschiMeanValuePointBrillouin1973}%
  \BibitemOpen
  \bibfield  {author} {\bibinfo {author} {\bibfnamefont {A.}~\bibnamefont
  {Baldereschi}},\ }\href {\doibase 10.1103/PhysRevB.7.5212} {\bibfield
  {journal} {\bibinfo  {journal} {Physical Review B}\ }\textbf {\bibinfo
  {volume} {7}},\ \bibinfo {pages} {5212} (\bibinfo {year} {1973})}\BibitemShut
  {NoStop}%
\bibitem [{\citenamefont {Zhang}\ \emph {et~al.}(2018)\citenamefont {Zhang},
  \citenamefont {Reilly}, \citenamefont {Tkatchenko},\ and\ \citenamefont
  {Scheffler}}]{zhangPerformanceVariousDensityfunctional2018}%
  \BibitemOpen
  \bibfield  {author} {\bibinfo {author} {\bibfnamefont {G.-X.}\ \bibnamefont
  {Zhang}}, \bibinfo {author} {\bibfnamefont {A.~M.}\ \bibnamefont {Reilly}},
  \bibinfo {author} {\bibfnamefont {A.}~\bibnamefont {Tkatchenko}}, \ and\
  \bibinfo {author} {\bibfnamefont {M.}~\bibnamefont {Scheffler}},\ }\href
  {\doibase 10.1088/1367-2630/aac7f0} {\bibfield  {journal} {\bibinfo
  {journal} {New Journal of Physics}\ }\textbf {\bibinfo {volume} {20}},\
  \bibinfo {pages} {063020} (\bibinfo {year} {2018})}\BibitemShut {NoStop}%
\bibitem [{\citenamefont {Schimka}, \citenamefont {Harl},\ and\ \citenamefont
  {Kresse}(2011)}]{schimkaImprovedHybridFunctional2011}%
  \BibitemOpen
  \bibfield  {author} {\bibinfo {author} {\bibfnamefont {L.}~\bibnamefont
  {Schimka}}, \bibinfo {author} {\bibfnamefont {J.}~\bibnamefont {Harl}}, \
  and\ \bibinfo {author} {\bibfnamefont {G.}~\bibnamefont {Kresse}},\ }\href
  {\doibase 10.1063/1.3524336} {\bibfield  {journal} {\bibinfo  {journal} {The
  Journal of Chemical Physics}\ }\textbf {\bibinfo {volume} {134}},\ \bibinfo
  {pages} {024116} (\bibinfo {year} {2011})}\BibitemShut {NoStop}%
\bibitem [{\citenamefont
  {Bl{\"o}chl}(1994)}]{blochlProjectorAugmentedwaveMethod1994}%
  \BibitemOpen
  \bibfield  {author} {\bibinfo {author} {\bibfnamefont {P.~E.}\ \bibnamefont
  {Bl{\"o}chl}},\ }\href {\doibase 10.1103/PhysRevB.50.17953} {\bibfield
  {journal} {\bibinfo  {journal} {Physical Review B}\ }\textbf {\bibinfo
  {volume} {50}},\ \bibinfo {pages} {17953} (\bibinfo {year}
  {1994})}\BibitemShut {NoStop}%
\bibitem [{\citenamefont {Kresse}\ and\ \citenamefont
  {Joubert}(1999)}]{kresseUltrasoftPseudopotentialsProjector1999}%
  \BibitemOpen
  \bibfield  {author} {\bibinfo {author} {\bibfnamefont {G.}~\bibnamefont
  {Kresse}}\ and\ \bibinfo {author} {\bibfnamefont {D.}~\bibnamefont
  {Joubert}},\ }\href {\doibase 10.1103/PhysRevB.59.1758} {\bibfield  {journal}
  {\bibinfo  {journal} {Physical Review B}\ }\textbf {\bibinfo {volume} {59}},\
  \bibinfo {pages} {1758} (\bibinfo {year} {1999})}\BibitemShut {NoStop}%
\bibitem [{\citenamefont
  {Becke}(1993)}]{beckeDensityfunctionalThermochemistryIII1993}%
  \BibitemOpen
  \bibfield  {author} {\bibinfo {author} {\bibfnamefont {A.~D.}\ \bibnamefont
  {Becke}},\ }\href {\doibase 10.1063/1.464913} {\bibfield  {journal} {\bibinfo
   {journal} {The Journal of Chemical Physics}\ }\textbf {\bibinfo {volume}
  {98}},\ \bibinfo {pages} {5648} (\bibinfo {year} {1993})}\BibitemShut
  {NoStop}%
\bibitem [{\citenamefont {Adamo}\ and\ \citenamefont
  {Barone}(1999)}]{adamoReliableDensityFunctional1999}%
  \BibitemOpen
  \bibfield  {author} {\bibinfo {author} {\bibfnamefont {C.}~\bibnamefont
  {Adamo}}\ and\ \bibinfo {author} {\bibfnamefont {V.}~\bibnamefont {Barone}},\
  }\href {\doibase 10.1063/1.478522} {\bibfield  {journal} {\bibinfo  {journal}
  {The Journal of Chemical Physics}\ }\textbf {\bibinfo {volume} {110}},\
  \bibinfo {pages} {6158} (\bibinfo {year} {1999})}\BibitemShut {NoStop}%
\bibitem [{\citenamefont {Schimka}\ \emph {et~al.}(2013)\citenamefont
  {Schimka}, \citenamefont {Gaudoin}, \citenamefont {Klime{\v s}},
  \citenamefont {Marsman},\ and\ \citenamefont
  {Kresse}}]{schimkaLatticeConstantsCohesive2013}%
  \BibitemOpen
  \bibfield  {author} {\bibinfo {author} {\bibfnamefont {L.}~\bibnamefont
  {Schimka}}, \bibinfo {author} {\bibfnamefont {R.}~\bibnamefont {Gaudoin}},
  \bibinfo {author} {\bibfnamefont {J.}~\bibnamefont {Klime{\v s}}}, \bibinfo
  {author} {\bibfnamefont {M.}~\bibnamefont {Marsman}}, \ and\ \bibinfo
  {author} {\bibfnamefont {G.}~\bibnamefont {Kresse}},\ }\href {\doibase
  10.1103/PhysRevB.87.214102} {\bibfield  {journal} {\bibinfo  {journal}
  {Physical Review B}\ }\textbf {\bibinfo {volume} {87}},\ \bibinfo {pages}
  {214102} (\bibinfo {year} {2013})}\BibitemShut {NoStop}%
\end{thebibliography}%


\begin{thebibliography}{2}%
\makeatletter
\providecommand \@ifxundefined [1]{%
 \@ifx{#1\undefined}
}%
\providecommand \@ifnum [1]{%
 \ifnum #1\expandafter \@firstoftwo
 \else \expandafter \@secondoftwo
 \fi
}%
\providecommand \@ifx [1]{%
 \ifx #1\expandafter \@firstoftwo
 \else \expandafter \@secondoftwo
 \fi
}%
\providecommand \natexlab [1]{#1}%
\providecommand \enquote  [1]{``#1''}%
\providecommand \bibnamefont  [1]{#1}%
\providecommand \bibfnamefont [1]{#1}%
\providecommand \citenamefont [1]{#1}%
\providecommand \href@noop [0]{\@secondoftwo}%
\providecommand \href [0]{\begingroup \@sanitize@url \@href}%
\providecommand \@href[1]{\@@startlink{#1}\@@href}%
\providecommand \@@href[1]{\endgroup#1\@@endlink}%
\providecommand \@sanitize@url [0]{\catcode `\\12\catcode `\$12\catcode
  `\&12\catcode `\#12\catcode `\^12\catcode `\_12\catcode `\%12\relax}%
\providecommand \@@startlink[1]{}%
\providecommand \@@endlink[0]{}%
\providecommand \url  [0]{\begingroup\@sanitize@url \@url }%
\providecommand \@url [1]{\endgroup\@href {#1}{\urlprefix }}%
\providecommand \urlprefix  [0]{URL }%
\providecommand \Eprint [0]{\href }%
\providecommand \doibase [0]{https://doi.org/}%
\providecommand \selectlanguage [0]{\@gobble}%
\providecommand \bibinfo  [0]{\@secondoftwo}%
\providecommand \bibfield  [0]{\@secondoftwo}%
\providecommand \translation [1]{[#1]}%
\providecommand \BibitemOpen [0]{}%
\providecommand \bibitemStop [0]{}%
\providecommand \bibitemNoStop [0]{.\EOS\space}%
\providecommand \EOS [0]{\spacefactor3000\relax}%
\providecommand \BibitemShut  [1]{\csname bibitem#1\endcsname}%
\let\auto@bib@innerbib\@empty
\bibitem [{\citenamefont {Zhang}\ \emph {et~al.}(2018)\citenamefont {Zhang},
  \citenamefont {Reilly}, \citenamefont {Tkatchenko},\ and\ \citenamefont
  {Scheffler}}]{zhangPerformanceVariousDensityfunctional2018}%
  \BibitemOpen
  \bibfield  {author} {\bibinfo {author} {\bibfnamefont {G.-X.}\ \bibnamefont
  {Zhang}}, \bibinfo {author} {\bibfnamefont {A.~M.}\ \bibnamefont {Reilly}},
  \bibinfo {author} {\bibfnamefont {A.}~\bibnamefont {Tkatchenko}},\ and\
  \bibinfo {author} {\bibfnamefont {M.}~\bibnamefont {Scheffler}},\ }\bibfield
  {title} {\enquote {\bibinfo {title} {Performance of various
  density-functional approximations for cohesive properties of 64 bulk
  solids},}\ }\href {https://doi.org/10.1088/1367-2630/aac7f0} {\bibfield
  {journal} {\bibinfo  {journal} {New Journal of Physics}\ }\textbf {\bibinfo
  {volume} {20}},\ \bibinfo {pages} {063020} (\bibinfo {year}
  {2018})}\BibitemShut {NoStop}%
\bibitem [{\citenamefont {Schimka}, \citenamefont {Harl},\ and\ \citenamefont
  {Kresse}(2011)}]{schimkaImprovedHybridFunctional2011}%
  \BibitemOpen
  \bibfield  {author} {\bibinfo {author} {\bibfnamefont {L.}~\bibnamefont
  {Schimka}}, \bibinfo {author} {\bibfnamefont {J.}~\bibnamefont {Harl}},\ and\
  \bibinfo {author} {\bibfnamefont {G.}~\bibnamefont {Kresse}},\ }\bibfield
  {title} {\enquote {\bibinfo {title} {Improved hybrid functional for solids:
  {{The HSEsol}} functional},}\ }\href {https://doi.org/10.1063/1.3524336}
  {\bibfield  {journal} {\bibinfo  {journal} {The Journal of Chemical Physics}\
  }\textbf {\bibinfo {volume} {134}},\ \bibinfo {pages} {024116} (\bibinfo
  {year} {2011})}\BibitemShut {NoStop}%
\end{thebibliography}%

\end{document}


\title{Quartic-scaling random phase approximation for periodic solids from factorized direct ring coupled-cluster}

    \author{Xiliang Gong}
    \affiliation{Department of Chemistry and Biochemistry, University of Maryland, College Park, Maryland, 20742, USA}

    \author{Ruiheng Song}
    \affiliation{Department of Chemistry and Biochemistry, University of Maryland, College Park, Maryland, 20742, USA}

    \author{Hong-Zhou Ye}
    \email{hzye@umd.edu}
    \affiliation{Department of Chemistry and Biochemistry, University of Maryland, College Park, Maryland, 20742, USA}
    \affiliation{Institute for Physical Science and Technology, University of Maryland, College Park, Maryland, 20742, USA}

    \maketitle

    \tableofcontents

    \clearpage

    \section{Basis sets}
    \label{sec:basis}

    Basis set data for the modified all-electron cc-pVXZ and the GTH-cc-pVXZ basis sets used in this work (Sec.~III of the main text) are available in the following GitHub repository:
    \begin{center}
        \mbox{\footnotesize\url{https://github.com/hongzhouye/supporting_data/tree/main/2026/quartic_ccrpa}}
    \end{center}

    \section{Bulk properties of insulators and semiconductors}
    \label{sec:sc_benchmark}

    \Cref{tab:sc_a0,tab:sc_B0,tab:sc_Ecoh} list the lattice constants ($a_0$), bulk moduli ($B_0$), and cohesive energies ($E_{\textrm{coh}}$) of the 10 insulators and semiconductors shown in Fig.~3 of the main text, extrapolated to the thermodynamic and complete basis set limits as described in Sec.~III of the main text.
    The experimental reference data are taken from Refs.~\onlinecite{zhangPerformanceVariousDensityfunctional2018,schimkaImprovedHybridFunctional2011}.
    The mean absolute errors (MAEs) relative to experiment in the last row of each table are those summarized in Table~I of the main text.

    \begin{table}[!htb]
        \centering
        \small
        \caption{Lattice constants $a_0$ (\AA) of the 10 insulators and semiconductors.}
        \label{tab:sc_a0}
        \begin{threeparttable}
        \begin{tabular}{l*{9}{c}}
        \hline\hline
        & & \multicolumn{5}{c}{HF reference} & \multicolumn{3}{c}{PBE reference} \\
        \cline{3-7} \cline{8-10}
        Solid & Expt. & HF & MP2 & CC-RPA & \shortstack{CC-RPA\\+SOSEX} & \shortstack{SCS-RPA\\+SOSEX\tnote{a}}
        & PBE & CC-RPA & \shortstack{CC-RPA\\+SOSEX} \\
        \hline
        C & 3.553 & 3.549 & 3.543 & 3.534 & 3.529 & 3.531 & 3.568 & 3.566 & 3.542 \\
        Si & 5.421 & 5.509 & 5.408 & 5.431 & 5.442 & 5.434 & 5.472 & 5.446 & 5.442 \\
        SiC & 4.347 & 4.370 & 4.355 & 4.340 & 4.342 & 4.340 & 4.384 & 4.372 & 4.355 \\
        BN & 3.593 & 3.599 & 3.599 & 3.584 & 3.580 & 3.582 & 3.623 & 3.614 & 3.592 \\
        BP & 4.525 & 4.584 & 4.503 & 4.517 & 4.523 & 4.518 & 4.547 & 4.541 & 4.530 \\
        AlN & 4.368 & 4.366 & 4.391 & 4.358 & 4.356 & 4.357 & 4.406 & 4.393 & 4.372 \\
        AlP & 5.448 & 5.541 & 5.451 & 5.467 & 5.479 & 5.471 & 5.506 & 5.480 & 5.478 \\
        LiH & 3.979 & 4.103 & 3.963 & 3.978 & 3.993 & 3.982 & 3.992 & 3.978 & 3.977 \\
        LiF & 3.973 & 3.994 & 3.994 & 3.961 & 3.953 & 3.956 & 4.061 & 3.983 & 3.954 \\
        LiCl & 5.072 & 5.261 & 5.025 & 5.080 & 5.099 & 5.085 & 5.148 & 5.061 & 5.070 \\
        \hline
        MAE &  & 0.061 & 0.017 & 0.010 & 0.017 & 0.013 & 0.043 & 0.018 & 0.010 \\
        \hline\hline
\end{tabular}

        \begin{tablenotes}
            \footnotesize
            \item[a] $(c_{\textrm{OS}}, c_{\textrm{SS}}) = (1.54, 0.52)$; see Sec.~IV\,D of the main text.
        \end{tablenotes}
        \end{threeparttable}
    \end{table}

    \begin{table}[!htb]
        \centering
        \small
        \caption{Bulk moduli $B_0$ (GPa) of the 10 insulators and semiconductors.}
        \label{tab:sc_B0}
        \begin{threeparttable}
        \begin{tabular}{l*{9}{c}}
        \hline\hline
        & & \multicolumn{5}{c}{HF reference} & \multicolumn{3}{c}{PBE reference} \\
        \cline{3-7} \cline{8-10}
        Solid & Expt. & HF & MP2 & CC-RPA & \shortstack{CC-RPA\\+SOSEX} & \shortstack{SCS-RPA\\+SOSEX\tnote{a}}
        & PBE & CC-RPA & \shortstack{CC-RPA\\+SOSEX} \\
        \hline
        C & 453.3 & 497.0 & 461.2 & 488.4 & 499.7 & 494.3 & 434.8 & 440.8 & 479.2 \\
        Si & 100.3 & 103.3 & 102.5 & 106.6 & 106.3 & 106.5 & 87.7 & 98.6 & 103.1 \\
        SiC & 228.9 & 244.5 & 230.5 & 245.1 & 247.7 & 246.6 & 214.9 & 224.2 & 238.6 \\
        BN & 410.2 & 429.9 & 396.8 & 424.4 & 431.7 & 428.2 & 371.0 & 387.6 & 416.5 \\
        BP & 168.0 & 175.9 & 181.5 & 184.9 & 184.9 & 185.2 & 161.8 & 171.8 & 180.6 \\
        AlN & 206.0 & 229.7 & 203.3 & 224.1 & 227.0 & 225.5 & 191.7 & 205.5 & 219.3 \\
        AlP & 87.0 & 95.2 & 95.9 & 98.8 & 98.3 & 98.7 & 82.6 & 92.9 & 96.4 \\
        LiH & 40.1 & 32.2 & 38.5 & 38.1 & 37.1 & 37.8 & 35.8 & 38.3 & 38.2 \\
        LiF & 75.4 & 78.0 & 74.8 & 80.8 & 82.0 & 81.5 & 67.1 & 78.0 & 82.6 \\
        LiCl & 37.3 & 29.4 & 38.6 & 36.8 & 35.8 & 36.5 & 31.4 & 38.1 & 37.5 \\
        \hline
        MAE &  & 14.0 & 5.4 & 12.7 & 15.3 & 14.0 & 12.8 & 5.7 & 8.9 \\
        \hline\hline
\end{tabular}

        \begin{tablenotes}
            \footnotesize
            \item[a] $(c_{\textrm{OS}}, c_{\textrm{SS}}) = (1.54, 0.52)$; see Sec.~IV\,D of the main text.
        \end{tablenotes}
        \end{threeparttable}
    \end{table}

    \begin{table}[!htb]
        \centering
        \small
        \caption{Cohesive energies $E_{\textrm{coh}}$ (eV per atom) of the 10 insulators and semiconductors.}
        \label{tab:sc_Ecoh}
        \begin{threeparttable}
        \begin{tabular}{l*{9}{c}}
        \hline\hline
        & & \multicolumn{5}{c}{HF reference} & \multicolumn{3}{c}{PBE reference} \\
        \cline{3-7} \cline{8-10}
        Solid & Expt. & HF & MP2 & CC-RPA & \shortstack{CC-RPA\\+SOSEX} & \shortstack{SCS-RPA\\+SOSEX\tnote{a}}
        & PBE & CC-RPA & \shortstack{CC-RPA\\+SOSEX} \\
        \hline
        C & 7.55 & 5.34 & 8.05 & 7.14 & 7.18 & 7.55 & 7.82 & 7.02 & 7.52 \\
        Si & 4.70 & 3.08 & 5.14 & 4.37 & 4.40 & 4.67 & 4.61 & 4.41 & 4.78 \\
        SiC & 6.47 & 4.56 & 6.94 & 6.12 & 6.16 & 6.48 & 6.46 & 6.04 & 6.48 \\
        BN & 6.76 & 4.78 & 7.24 & 6.48 & 6.48 & 6.90 & 7.03 & 6.47 & 6.77 \\
        BP & 5.14 & 3.45 & 5.71 & 4.91 & 4.93 & 5.24 & 5.35 & 4.94 & 5.24 \\
        AlN & 5.85 & 3.91 & 6.15 & 5.47 & 5.42 & 5.84 & 5.76 & 5.55 & 5.74 \\
        AlP & 4.31 & 2.77 & 4.60 & 3.97 & 3.98 & 4.27 & 4.14 & 4.06 & 4.29 \\
        LiH & 2.49 & 1.84 & 2.43 & 2.26 & 2.32 & 2.51 & 2.39 & 2.42 & 2.51 \\
        LiF & 4.46 & 3.37 & 4.61 & 4.24 & 4.21 & 4.40 & 4.34 & 4.21 & 4.41 \\
        LiCl & 3.58 & 2.74 & 3.72 & 3.40 & 3.42 & 3.56 & 3.40 & 3.35 & 3.62 \\
        \hline
        MAE &  & 1.55 & 0.34 & 0.29 & 0.28 & 0.04 & 0.15 & 0.28 & 0.05 \\
        \hline\hline
\end{tabular}

        \begin{tablenotes}
            \footnotesize
            \item[a] $(c_{\textrm{OS}}, c_{\textrm{SS}}) = (1.54, 0.52)$; see Sec.~IV\,D of the main text.
        \end{tablenotes}
        \end{threeparttable}
    \end{table}

    \clearpage

    \section{FNO-CCSD correlation energies}
    \label{sec:fno}

\begin{figure*}[!htb]
        \centering
        \includegraphics[width=\textwidth]{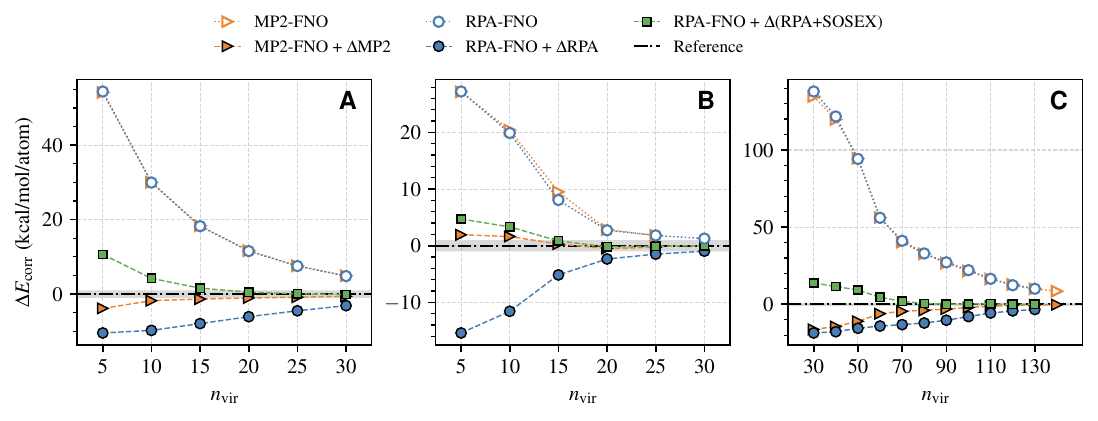}
        \caption{Deviation of the FNO-CCSD correlation energy from the reference, $\Delta E_{\textrm{corr}}$, as a function of $n_{\textrm{vir}}$ for (A) diamond, (B) BCC Li, and (C) FCC Cu, including the uncorrected MP2-FNO and RPA-FNO results (hollow markers).
        The reference is the same as in Fig.~5 of the main text.
        For Cu, the results for $n_{\textrm{vir}} = 10$ and 20 are not shown; they are listed in \Cref{tab:fno_Cu}.
        The shaded area indicates $\pm1$~kcal/mol per atom.}
        \label{fig:fno_si}
    \end{figure*}

    \Cref{tab:fno_diamond,tab:fno_Li,tab:fno_Cu} list the FNO-CCSD correlation energies of diamond, BCC Li, and FCC Cu obtained with MP2- and RPA-based NOs, with and without the external corrections, as functions of the number of virtual NOs kept per $k$-point, $n_{\textrm{vir}}$.
    These data underlie Fig.~5 of the main text.
    Diamond and Li use $3\times3\times3$ $k$-point meshes, and Cu uses the four-atom conventional cell with a $2\times2\times2$ $k$-point mesh; all calculations use the TZ basis sets.
    \Cref{fig:fno_si} shows the same data as Fig.~5 of the main text, together with the uncorrected MP2-FNO and RPA-FNO correlation energies.
    Without an external correction, the MP2-FNO and RPA-FNO correlation energies converge slowly and nearly identically with $n_{\textrm{vir}}$ for all three solids.

    \begin{table}[!htb]
        \centering
        \small
        \caption{FNO-CCSD correlation energies (Ha per atom) of diamond.
        The canonical CCSD correlation energy, used as the reference in Fig.~5 of the main text, is $-0.152407$~Ha per atom.}
        \label{tab:fno_diamond}
        \begin{tabular}{c*{5}{c}}
        \hline\hline
        $n_{\textrm{vir}}$ & MP2-FNO & \shortstack{MP2-FNO\\+$\Delta$MP2} & RPA-FNO & \shortstack{RPA-FNO\\+$\Delta$RPA}
        & \shortstack{RPA-FNO\\+$\Delta$(RPA+SOSEX)} \\
        \hline
        5 & $-0.066107$ & $-0.158524$ & $-0.065667$ & $-0.169055$ & $-0.135434$ \\
        10 & $-0.104529$ & $-0.155235$ & $-0.104664$ & $-0.167959$ & $-0.145684$ \\
        15 & $-0.123171$ & $-0.154541$ & $-0.123354$ & $-0.165054$ & $-0.149893$ \\
        20 & $-0.133800$ & $-0.154106$ & $-0.134005$ & $-0.162089$ & $-0.151610$ \\
        25 & $-0.140306$ & $-0.153725$ & $-0.140415$ & $-0.159563$ & $-0.152323$ \\
        30 & $-0.144574$ & $-0.153382$ & $-0.144703$ & $-0.157362$ & $-0.152552$ \\
        \hline\hline
\end{tabular}

    \end{table}

    \begin{table}[!htb]
        \centering
        \small
        \caption{FNO-CCSD correlation energies (Ha per atom) of BCC Li.
        The RPA-FNO+$\Delta$(RPA+SOSEX) value at $n_{\textrm{vir}} = 30$ is used as the estimated CCSD reference in Fig.~5 of the main text.}
        \label{tab:fno_Li}
        \begin{tabular}{c*{5}{c}}
        \hline\hline
        $n_{\textrm{vir}}$ & MP2-FNO & \shortstack{MP2-FNO\\+$\Delta$MP2} & RPA-FNO & \shortstack{RPA-FNO\\+$\Delta$RPA}
        & \shortstack{RPA-FNO\\+$\Delta$(RPA+SOSEX)} \\
        \hline
        5 & $-0.022022$ & $-0.062250$ & $-0.021923$ & $-0.089869$ & $-0.057814$ \\
        10 & $-0.032769$ & $-0.062741$ & $-0.033602$ & $-0.083780$ & $-0.060019$ \\
        15 & $-0.050165$ & $-0.064841$ & $-0.052459$ & $-0.073536$ & $-0.063971$ \\
        20 & $-0.060794$ & $-0.066112$ & $-0.060982$ & $-0.069050$ & $-0.065644$ \\
        25 & $-0.062427$ & $-0.065761$ & $-0.062413$ & $-0.067694$ & $-0.065461$ \\
        30 & -- & -- & $-0.063313$ & $-0.066849$ & $-0.065317$ \\
        \hline\hline
\end{tabular}

    \end{table}

    \begin{table}[!htb]
        \centering
        \small
        \caption{FNO-CCSD correlation energies (Ha per atom) of FCC Cu.
        The RPA-FNO+$\Delta$(RPA+SOSEX) value at $n_{\textrm{vir}} = 130$ is used as the estimated CCSD reference in Fig.~5 of the main text.}
        \label{tab:fno_Cu}
        \begin{tabular}{c*{5}{c}}
        \hline\hline
        $n_{\textrm{vir}}$ & MP2-FNO & \shortstack{MP2-FNO\\+$\Delta$MP2} & RPA-FNO & \shortstack{RPA-FNO\\+$\Delta$RPA}
        & \shortstack{RPA-FNO\\+$\Delta$(RPA+SOSEX)} \\
        \hline
        10 & $-0.091723$ & $-0.539969$ & $-0.086865$ & $-0.484429$ & $-0.398408$ \\
        20 & $-0.200913$ & $-0.505129$ & $-0.187981$ & $-0.492595$ & $-0.428048$ \\
        30 & $-0.255179$ & $-0.495721$ & $-0.250034$ & $-0.499382$ & $-0.447766$ \\
        40 & $-0.278935$ & $-0.492736$ & $-0.275841$ & $-0.498116$ & $-0.451389$ \\
        50 & $-0.319106$ & $-0.487300$ & $-0.319679$ & $-0.494557$ & $-0.455066$ \\
        60 & $-0.380250$ & $-0.479506$ & $-0.380490$ & $-0.492245$ & $-0.462609$ \\
        70 & $-0.405697$ & $-0.477006$ & $-0.404209$ & $-0.490796$ & $-0.466614$ \\
        80 & $-0.417709$ & $-0.476056$ & $-0.417293$ & $-0.489129$ & $-0.468965$ \\
        90 & $-0.427229$ & $-0.474717$ & $-0.426470$ & $-0.486246$ & $-0.469635$ \\
        100 & $-0.435501$ & $-0.473069$ & $-0.434582$ & $-0.482485$ & $-0.469435$ \\
        110 & $-0.443715$ & $-0.471706$ & $-0.443492$ & $-0.478819$ & $-0.469419$ \\
        120 & $-0.449255$ & $-0.470978$ & $-0.450134$ & $-0.476601$ & $-0.469676$ \\
        130 & $-0.453846$ & $-0.470399$ & $-0.453785$ & $-0.475125$ & $-0.469800$ \\
        140 & $-0.456212$ & $-0.470268$ & -- & -- & -- \\
        \hline\hline
\end{tabular}

    \end{table}

    \clearpage

    \bibliography{refs_si}